\documentclass[11pt,a4paper]{article}
\usepackage[T1]{fontenc}
\usepackage[utf8]{inputenc}
\usepackage{lmodern}
\usepackage[margin=2.5cm]{geometry}
\usepackage{graphicx}
\usepackage[font=bf,position=top,skip=6pt]{caption} 
\usepackage{longtable,booktabs,array,calc,multirow}
\usepackage{xurl}
\usepackage{hyperref}
\title{Automated Collection of Data on Occupational Regulation Using AI Agents}
\author{V\'it Mach\'a\v{c}ek\thanks{Corresponding author: \href{mailto:vitekzkytek@gmail.com}{vitekzkytek@gmail.com}} \and Karol\'ina H\'ajkov\'a \and \v{S}t\v{e}p\'an R\r{u}t\\[1ex]
\normalsize Government Analytical Unit, Office of the Government of the Czech Republic}
\date{}

\begin{document}
\maketitle

\begin{abstract}
\emph{Context:} Detailed and comparable data on entry regulation in the professions are almost non-existent, particularly in the EU, and collecting them manually takes years.

\emph{Data:} We present a dataset on entry regulation covering 53 professions in 48 jurisdictions (the 27 EU member states, 15 other OECD countries and 6 US states), a total of 2,544 profession × country pairs. For each pair, it describes the regulatory regimes, qualification tracks, reserved activities and other entry requirements in a structured format, accompanied by a research report with references to the relevant legislation.

\emph{Method:} The data were collected by AI agents that independently searched the web in the language of the country concerned. The findings were then converted into a unified data model, which distinguishes the individual regulatory regimes within each pair, both licensed and unregulated, and describes for each of them the mechanism of regulation (type of authorization, mandatory chamber membership), the qualification tracks (education, practical experience, examination) and the reserved activities.

\emph{Validation:} Measured against a manually verified reference dataset (18 pairs, 300 evaluation questions), the tool answered 90\% of the questions correctly and captured all expected regulatory regimes. The validation measures whether the output contains the key facts, not whether it adds redundant or false information to them.

\emph{Applications:} The dataset supports international comparisons of regulation, the identification of candidates for simplification, and research into the effects of individual regulatory instruments. It is available for download from the Zenodo repository (\url{https://doi.org/10.5281/zenodo.25398110}), together with an interactive browser (\href{https://vitekzkytek.cz/regulated-professions-explorer/}{https://vitekzkytek.cz/regulated-professions-explorer}).

\emph{Implications:} AI agents are now capable of reliably collecting detailed data on occupational regulation from legislative sources. Using AI to measure regulation can therefore bring significant gains both for empirical research and for policy practice.
\end{abstract}

\section{Introduction}\label{introduction}

Barriers to entry into a profession are widespread regulatory instruments in the labor market. In both the US and the EU, approximately 22\% of workers hold a government-issued license (BLS, 2026; Koumenta \& Pagliero, 2019). This average, however, conceals considerable variation: from 14\% (Denmark) to 33\% (Germany) among EU member states, and from 14\% (Georgia) to 27\% (Nevada) among US states (Kleiner \& Vorotnikov, 2018; Koumenta \& Pagliero, 2019). As recently as the early 1950s, the share in the US was less than 5\% of the workforce (U.S. Department of the Treasury et al., 2015).

Comparable data on entry regulation are currently available from several sources. At the international level, the OECD's Product Market Regulation (PMR) indicators assess the regulation of six professions on the basis of a questionnaire completed by national administrations once every five years. They are complemented by an OECD study covering fifteen occupations in 18 OECD countries, India and South Africa (von Rueden \& Bambalaite, 2020). Some data are produced in the US: West Virginia University maintains the KRRC database, which covers 50 occupations (Norris et al., 2024), and the License to Work study by the non-profit Institute for Justice maps licensing requirements for 102 occupations (Knepper et al., 2022), which the organization uses in its advocacy for easier access to occupations. In the European context, data availability is very limited. The European Commission does operate a database of regulated professions, which serves as a directory of existing legislation populated by the member states. However, the EC data are too shallow to be used for policy analysis or economic research.

Existing measurements rely on extremely labor-intensive manual work. In the US, data collection for the third edition of License to Work (102 occupations) took more than two years (Knepper et al., 2022), while the first edition of the KRRC database (50 occupations) took one year (Norris et al., 2024). Any subsequent update may require an amount of work comparable to that of the original analysis.

The empirical literature usually treats licensing as a binary variable: a worker (or an occupation in a given state) either is licensed or is not. The variable is most often obtained from surveys in which respondents state whether they hold a government-issued license or whether they could legally practice their occupation without one. Key estimates of the effects of licensing also rest on this type of measurement. Kleiner and Soltas (2023) use the US Current Population Survey to derive the share of licensed workers by occupation and state, and exploit differences between states to estimate the effects on wages, employment and overall welfare. Koumenta and Pagliero (2019) use a 2015 EU survey to estimate the wage premium of licensed workers in the EU. Most of the literature on the wage premium, labor supply and mobility proceeds in a similar way (e.g. Kleiner \& Krueger, 2013; Gittleman et al., 2018; Blair \& Chung, 2019).

Some studies analyze individual factors, such as the difficulty of the bar examination (Pagliero, 2011) or the scope of practice of nurses (Kleiner et al., 2016). Only rarely does the literature describe regulation comprehensively. Farronato et al. (2024), for example, summarize the ``stringency of regulation'' of 20 occupations in US states in a single index. They take into account fees, examinations, minimum age, education and experience, and combine the individual components using principal component analysis (PCA). The OECD index (von Rueden \& Bambalaite, 2020), used by Bambalaite et al. (2020), combines administrative, qualification and mobility requirements with equal weights.

The purpose of this paper is to assess the potential for replacing the work of human annotators with artificial intelligence. AI can radically reduce the cost of data collection and substantially shorten the time it requires, in some cases by up to 90\% (Wilson et al., 2024), while maintaining a reasonable level of accuracy (Afane et al., 2026). It also considerably lowers language barriers: in the European context, for example, 24 official languages make systematic data collection by humans practically prohibitively expensive. The fundamental advantage of an AI agent is the very low cost of analyzing one additional occupation and country. With low marginal costs, the analysis can easily be scaled to a large number of countries and professions.

The main beneficiaries of lower data collection costs will be governments and economic research. Governments will be able to obtain comparisons with other countries for a specific reform quickly and cheaply, including for professions that have not been mapped before. Whether other countries choose to regulate a given profession can in turn be a useful signal of the adequacy of regulation. Regularly updated and comparable data will also facilitate international harmonization. The economic literature, for its part, will gain sufficiently detailed data on individual instruments (length of practical experience, examinations, chamber membership, scope of reserved activities), making it possible to distinguish their effects on prices, wages and employment.

Specifically, the tool is for systematic mapping of professions in the countries covered. The result is a comprehensive and comparable database that can be updated regularly and can serve as a basis for international comparison and subsequent harmonization, or as a source of structured data for economic research.

As part of this work, we created such a database for pilot use and illustration. An interactive visualization of these data is available at \href{https://vitekzkytek.cz/regulated-professions-explorer/}{https://vitekzkytek.cz/regulated-professions-explorer}. The data are also permanently archived in the Zenodo repository (\url{https://doi.org/10.5281/zenodo.25398110}). The map of professions and countries shows where entry is licensed, how long it takes to obtain authorization, and whether an examination or chamber membership is required. For each profession × country pair, the complete underlying data produced by the agents can be accessed directly.

This paper also makes the case for others to use AI in a similar way. We argue that AI agents are now capable of reliably collecting detailed data from legislative sources, that comparable indicators of regulation can be constructed on top of such data, and that using AI to measure regulation can bring significant gains both for empirical research and for policy practice. To the best of our knowledge, only two papers have so far used AI agents that independently search the open web to build structured datasets. Zhu et al. (2026) compile biographies of approximately 600 politicians from China, the US and OECD countries in this way. Afonso et al. (2026) use a similar method, Deep Research on a Loop (DRIL), to update the GTED database of tax expenditures.

At the same time, as the quality of AI agents improves, so does the likelihood that such an approach can work. Each new generation of models generally brings improvements on validation tasks: the length of tasks that agents can complete independently doubles roughly every few months (Kwa et al., 2025; METR, 2026), and on a number of benchmarks the performance of frontier models has increased by tens of percentage points within a single year (Stanford HAI, 2026).

Improvements can be observed not only in general agentic capabilities but also in specifically legal ones. On the LegalBench benchmark, which mainly tests discrete tasks in the understanding of legal texts, the best models achieve an accuracy of around 88\% (Vals AI, 2026a), and in US legal research they have outperformed a control group of lawyers (Vals AI, 2025). Some concerns nevertheless remain. Model performance has historically been lower outside Anglo-American law and English-language sources (Fan et al., 2026; Wilson et al., 2024). In addition to the fabrication of non-existent facts and sources (so-called hallucination; Magesh et al., 2025), more recent literature points to a less conspicuous type of error: the model cites a genuine and relevant source but derives from it a claim that the source does not support or interprets or applies it incorrectly (Taranukhin \& Shwartz, 2026). This type of error also proved to be an important one in our own validation.

Even today's frontier models, however, still fail at independent legal research. The Legal Research Bench benchmark (Vals AI, 2026b) consists of 413 open-ended questions on US federal and state law, for which agents search for answers on the web and in a database of court decisions. An answer is counted as correct only if it meets all the criteria and all the cited sources are verified. This strict test also shows that, despite rapid progress, agents still have room for improvement in independent legal research. Moreover, gains on public benchmarks may not fully translate into practice, which underlines the need for validation on one's own data.

\section{The economic context of licensing}\label{the-economic-context-of-licensing}

The traditional economic rationale for licensing is based on information asymmetry: for many services, customers are unable to assess the quality of a provider in advance, and the argument is strongest where poor-quality work can cause serious harm (U.S. Department of the Treasury et al., 2015). Besides information asymmetry, occupational regulation is also justified by the negative externalities of poorly performed work (Vitale \& Bitetti, 2026). More recent evidence, however, shows that this argument weakens where customers have access to other signals of quality: on online platforms, their decisions are based more on reviews and price than on licenses (Farronato et al., 2024).

Licensing is also often justified as a means of ensuring the quality of services or products, the safety of consumers and workers, or demand for vocational education in the regulated field. However, the existing literature on this topic is rather scarce, and its conclusions can rarely be interpreted causally. Older literature relies mainly on cross-state comparisons, which do not permit causal conclusions (for an overview, see U.S. Department of the Treasury et al., 2015). Studies with a more credible design, which exploit the introduction of regulation in different states at different times, generally do not find that stricter regulation increases quality: it may deter not only the weakest but also the most capable candidates from entering the field (Barrios, 2022; Larsen et al., 2020; Angrist \& Guryan, 2008).

The benefits and costs of entry regulation are distributed asymmetrically: many of the benefits are concentrated among license holders, whereas most of the costs are dispersed among consumers and potential new providers. Professional associations therefore have a much stronger incentive to lobby than the consumers who bear most of the costs of regulation (Olson, 1965; Stigler, 1971). In addition to protecting consumers, regulation can therefore also serve as an instrument for restricting supply and raising prices (Friedman, 1962).

Evidence that occupational regulation has unintended effects in the form of restricted supply and higher prices is provided, for example, by Kleiner and Soltas (2023). According to their estimates, licensing raises hourly wages in an occupation by approximately 15\% and reduces employment by approximately 29\%, and by 48\% among workers under the age of 25. Total surplus in the occupation falls by 12\% on average, with roughly 70\% of the loss borne by workers and 30\% by consumers. In the EU, holding a license is associated with an hourly wage that is 4\% higher on average (Koumenta \& Pagliero, 2019).

\section{Methodology}\label{methodology}

The tool is an agentic pipeline that, for a given profession and country, uses web search to identify the regulation governing entry into the profession and stores it in a structured format.

\subsection{Data model}\label{data-model}

A relatively detailed data model lies at the core of the approach. Its purpose is to map differing legal frameworks onto a common set of categories and to describe the regulatory barriers to entry into a profession in sufficient detail. A properly specified model describes the actual obstacles faced by a person wishing to practice the profession. It comprises not only a list of fields to be completed but also their data types and, in some cases, enumerated lists of values. Another very important element is the descriptions, which set out the meaning of individual fields, the definitions of enumerated values and the treatment of borderline cases.

The data model is a key element of the agent's research brief, since its complete schema forms part of the prompt that initiates the analysis. Changes to the model itself, such as adding a field, modifying an enumeration or even rewording a field description, therefore directly affect the output. The data schema also prescribes the format of the output: for each combination of occupation and country, the final output of the tool is a JSON file structured exactly according to this schema.

The data structure must be flexible enough to describe regulatory regimes that operate in very different ways. The basic requirement is the ability to accommodate several licensing mechanisms that exist in parallel and cover different parts of professional practice. It is also relatively common for some parts of an occupation to be open to anyone without any barriers, while others are subject to a license. Figure 1 illustrates this using the regulation of legal services in Poland. Two separate licenses, adwokat and radca prawny, exist in parallel and cover largely overlapping activities. At the same time, general legal advice can be provided by anyone, so the same profession also contains an unregulated part that the data model must capture as a separate regime.

\begin{figure}[htbp]
\centering
\caption{Simplified internal structure of the regulation of legal services in Poland}
\includegraphics[width=\linewidth,height=0.8\textheight,keepaspectratio]{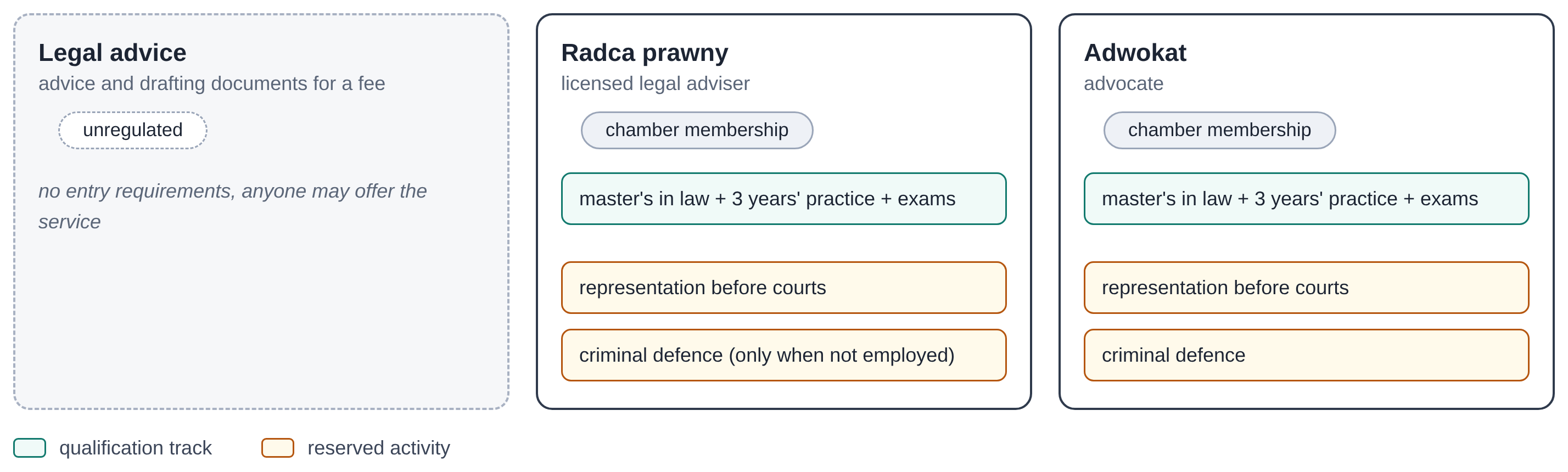}
\end{figure}

The data model also offers flexibility at other levels. (i) It allows several tracks to a license to be specified; some licenses, for example, can be obtained either through vocational education in the field or through a retraining course. (ii) It allows multiple ``reserved activities'' to be specified. (iii) It allows several specializations to be grouped under a single license (see below). The boundary between a separate ``license'' and a ``specialization'' within a single license is not always clear, as in the case of building architects and landscape architects in Czechia.

The resulting data model is a hierarchically organized JSON schema. At the top is the occupation × country pair, together with the main legislation governing entry into the profession. Below this level, the model distinguishes one or more regulatory regimes. In the case of legal services in Poland (Figure 1 above), these are the two specialized licenses, adwokat and radca prawny. An area of activity to which entry is not regulated, here the provision of general legal advice, is also treated as a separate regulatory regime. The ``regulatory regime'' defined in this way is the basic unit of analysis.

For each regulatory regime, the data model prescribes the structure of the information that describes it. By way of illustration, we present a specific example of the data output for the regulatory regime of advocates (adwokat) in Poland. For clarity, we describe the information in four groups: (a) regime characteristics, (b) qualification requirements, (c) reserved activities and (d) specializations (see Figure 2). An exact description of the individual data fields is available in Appendix A.

\begin{figure}[htbp]
\centering
\caption{Data model of occupational regulation: an illustrative example of advocates in Poland}
\includegraphics[width=\linewidth,height=0.8\textheight,keepaspectratio]{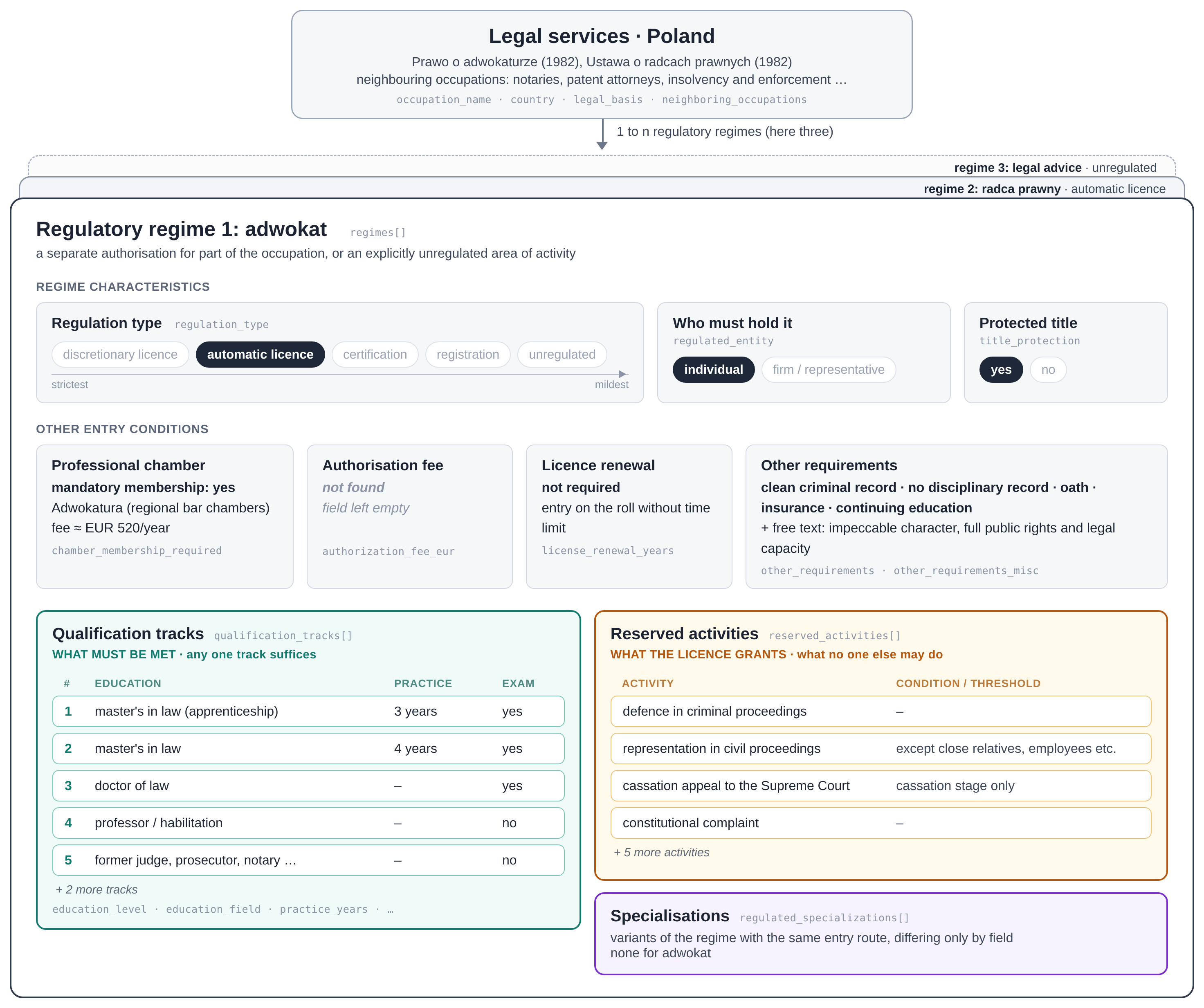}
\end{figure}

\begin{enumerate}
\def\labelenumi{\alph{enumi})}
\item
  \emph{Regime characteristics} (gray in the figure). These describe the mechanism of regulation: whether a license is mandatory or, conversely, the activity is entirely unrestricted. They also record whether each worker must hold the authorization personally or whether it is sufficient for the business to hold it, and whether the professional title is protected. This group also includes mandatory chamber membership, fees associated with entry and other entry requirements beyond qualifications, such as a clean criminal record or insurance.
\item
  \emph{Qualification requirements} (green in the figure). These describe what a candidate must fulfill in order to obtain authorization. Each track to authorization is defined by the required education, the length of mandatory practical experience and, where applicable, a professional examination.
\item
  \emph{Reserved activities} (orange in the figure). These describe what the holder of the authorization gains: the right to carry out activities that would otherwise be prohibited. For each activity, the model records the legal basis and any conditions or thresholds that further define the scope of the reservation.
\item
  \emph{Specializations} (purple in the figure). These capture variants of the same authorization that differ only in field and do not require additional qualifications. The model records only their names; a reserved activity can be linked to a particular specialization.
\end{enumerate}

\subsection{Analysis workflow}\label{analysis-workflow}

The analysis of a single profession × country pair can be divided into two phases: research and the structuring of the output. In the first phase, the research agent receives the name of the profession, the country and a detailed prompt with instructions. It has access to web search and to a workspace for notes. It searches primarily in the language of the country concerned and compiles its findings into a summary report.

Identifying reserved activities is a relatively difficult task that often requires separate searches in separate documents. It also calls for fairly advanced reasoning, since the aim is to find activities that a license holder may carry out and that would be prohibited without the license. For this reason, the task is not performed by the original research agent but is delegated to a specialized subagent, whose results are then incorporated into the report. The reason is purely pragmatic: with a clean context and independent planning, subagents were able to achieve better results on a difficult task. The outcome of this phase is a text file, report.md, which summarizes all relevant findings, including those of the subagents.

In the second phase, a language model converts the report into the data schema. It no longer alters the structure of the regimes and leaves empty any information not contained in the report; it must not add anything from its own knowledge. Every value in the resulting data can thus be traced to the report and, through it, to the underlying legislation. The output of this phase is the final data file, occupation.json.

\begin{figure}[htbp]
\centering
\caption{Architecture of the tool}
\includegraphics[width=\linewidth,height=0.8\textheight,keepaspectratio]{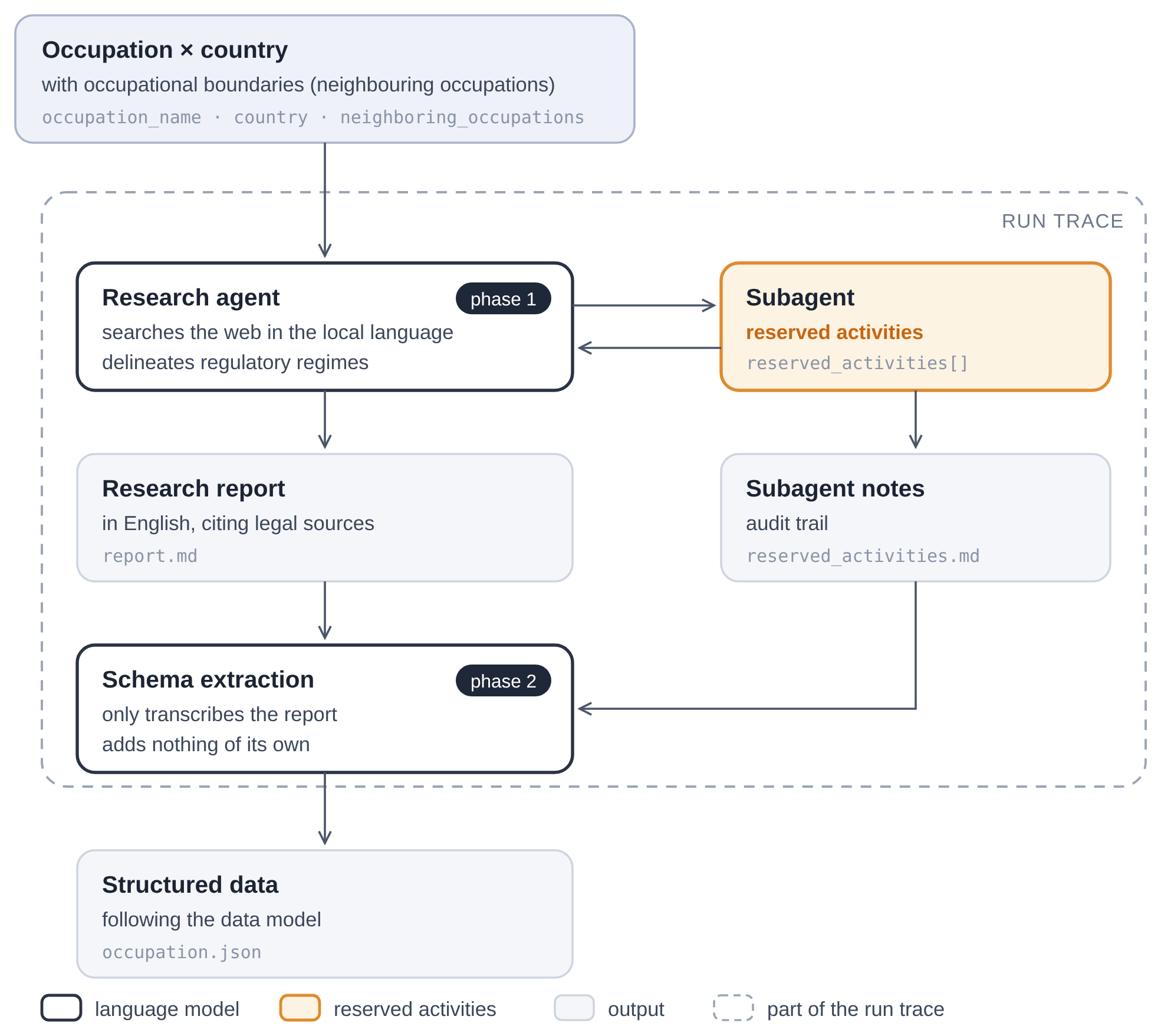}
\end{figure}

\subsubsection{Inputs to the tool and the boundaries of a profession}\label{inputs-to-the-tool-and-the-boundaries-of-a-profession}

At the start of the analysis, the tool expects a list of profession × country pairs. Particularly when a larger number of professions is to be analyzed at once, it is advisable to prepare this list with some care, as the names of professions can affect the quality of the output.

The original intention was to use the list of categories from the EU regulated professions database, the so-called generic names of professions. This database is created precisely in order to reveal existing barriers across member states, and its data are entered by member state officials. Its scope should therefore correspond well to the objectives of the mapping.

In the course of the project, however, problems emerged with the delimitation of boundaries between professions. The list contains names that are too broad alongside names that are too narrow. For example, \emph{Engineer} covers a very large number of widely differing professions, whereas \emph{Junior architect} also contains a reference to a career level. Professions often overlap: alongside \emph{Lawyer / Barrister / Solicitor} (roughly corresponding to the Czech advokát), there are also Corporate lawyer and \emph{Legal advisor}. Alongside \emph{Car mechanic}, there are also \emph{car technician} and \emph{Repair of motor vehicles}.

The boundaries of an occupation are often not clear-cut. This can be illustrated by three professions: interior designer (typically unregulated), architect (typically a standard architectural license) and design engineer (often a ``non-architectural, construction-related'' license). When analyzing a particular occupation, the tool is often uncertain whether or not to include a given regime. We therefore define an occupation not only positively, for example by the term ``architectural services'', but also negatively: it does not include ``urban planner'' or ``execution of construction works''. The system then has a much better understanding of the space in which it should search for regulatory regimes; in this case, it concludes that interior designers fall within the architectural occupation. In practice, the boundaries of an occupation are derived at the start of the analysis from the list of occupations to be analyzed. The system then deliberately leaves regimes that belong more closely to related occupations to a separate run. The result is a cleaner dataset.

\subsubsection{Delimitation of regulatory regimes}\label{delimitation-of-regulatory-regimes}

At the beginning of phase 1, the research agent must compile a list of regulatory regimes. The quality of this list determines how successful the tool will be in the later phases of the analysis. The agent therefore follows fixed rules. It first identifies all authorizations, protected titles and reservations of activities associated with the profession. It then analyzes this list. Items constitute separate regimes if their qualification tracks differ substantively. Variants that share the same qualification track and differ only in field are specializations of a single regime. The boundary between a separate regime and a specialization is not always obvious. In Czechia, for example, the authorization of architects is granted for different fields (architecture, spatial planning, landscape architecture), which differ in the required field of education but share the same process, examination and chamber. They can therefore be understood either as three regimes or as three specializations of a single regime.

The agent records an unregulated regime only if it verifies that a genuine market exists within the profession, that is, that there are actual businesses carrying out an activity for which they need no license. The model deliberately excludes transitional statuses, such as junior positions expected to develop later into a full license, and treats them instead as part of the qualification track (a typical example being a trainee lawyer).

The model intentionally does not capture certain situations: the recognition of foreign and EU qualifications; transitional provisions and tracks that are no longer open to new candidates (so-called grandfathering); employees who do not need their own authorization because they work under that of their employer; and functional or career grades that require no additional qualification (e.g. partner or manager). The agent must also justify its decision on the structure of regimes in the research report and list the candidates it rejected, together with the reasons.

\subsubsection{Technology stack}\label{technology-stack}

The tool is built on the deepagents library, which extends the LangChain and LangGraph frameworks with elements of autonomous agents. The research agent has two tools for working with the web, search and full-text page retrieval (both through the Tavily service), as well as a workspace with files in which it stores notes and extensive search results that would not fit into the context window. It plans its own approach: it draws up a list of tasks, updates it continuously and delegates part of the work to a subagent as needed. In the structuring phase, a language model populates a data schema defined in the Pydantic library; if the output does not conform to the schema, the model receives an error message and corrects the output. The individual steps taken by the agents are logged by the LangSmith service and can therefore be reviewed retrospectively. Unless stated otherwise, both phases use the Claude Sonnet 5.5 model.

\section{Description of the dataset}\label{description-of-the-dataset}

The dataset presented here contains information on 53 professions in 48 jurisdictions (the 27 EU member states, 15 other OECD countries and 6 US states), a total of 2,544 pairs. It is available from the Zenodo repository (\url{https://doi.org/10.5281/zenodo.25398110}). For each pair, the record contains the main output of the entire pipeline, a JSON file with structured data (occupation.json), together with the main output of the research phase in markdown format (report.md) and the text output of the separate subagent for reserved activities (reserved\_activities.md). The record further includes:

\begin{itemize}
\item
  a codebook describing every field of occupation.json and a machine-readable JSON Schema generated from the data model used for extraction (Appendix A gives an abridged version);
\item
  the list of professions with their definitions, neighboring occupations and group assignment;
\item
  the validation materials: the ground truth pairs, the evaluation questions generated from them as well as the evaluation results of four models (Claude Sonnet 5.5, GPT-6.2 Sol, GPT-6.1 Terra and GPT-6 Luna) for these pairs;
\item
  a pilot entry-barrier indicator: for each licensed regime, the estimated number of years a person with only a general upper-secondary education needs to obtain the license. The indicator is experimental, has not been validated and is not discussed in this paper.
\end{itemize}

The list of 53 professions included in the analysis is based on the generic names used in the EU regulated professions database, which we transformed, with the assistance of AI, into more clearly delimited categories with a comparable level of detail and well defined boundaries between them. We understand a profession as a market for services in which providers compete with one another (e.g. legal services ranging from lawyers to legal advisors but excluding judges and public prosecutors). For each profession, we also specified what it includes and excludes (see Methodology). The resulting list of 71 professions was divided into three groups according to two criteria: the benefit that including the profession in the data would bring and the expected quality of the tool's output. The first group (34 professions) meets both criteria; for the second (19 professions), we had doubts about one of them. The pilot dataset covers these two groups. The complete list, including definitions and group assignments, is available in the Zenodo dataset.

Data collection took approximately 16 hours between November 28 and 29, 2026, with 8 pairs processed in parallel at any time. The median pair took 2.7 minutes. Claude Sonnet 5.5 was used in both the research and the structuring phase, with the effort parameter set to ``medium''. At API list prices, the entire dataset cost USD 1,992.3, or USD 0.783 per pair on average. Of this amount, 72\% (USD 1,435) was spent on LLM tokens and USD 550 (28\%) on agentic search using the Tavily service. The remaining USD 7 was spent on the LangSmith service, which logs the individual steps taken by the agents and allows them to be analyzed retrospectively.

Figure 4 shows, for each profession and jurisdiction, whether and how the profession is regulated. The figure distinguishes three situations. In the first, the profession can be practiced only with a license. In the second, licensed regimes exist alongside regimes that require no license, so part of the work is open to anyone. In the third, there is no license at all. The figure further divides the cases without a license into two types. In the first, the state requires at least registration or certification; in the second, all regimes are unregulated. An interactive version of the figure is included in the dataset browser, where each profession × country pair can be opened down to the level of the research report.

\begin{figure}[htbp]
\centering
\caption{Regulation of professions by country and profession}
\includegraphics[width=\linewidth,height=0.8\textheight,keepaspectratio]{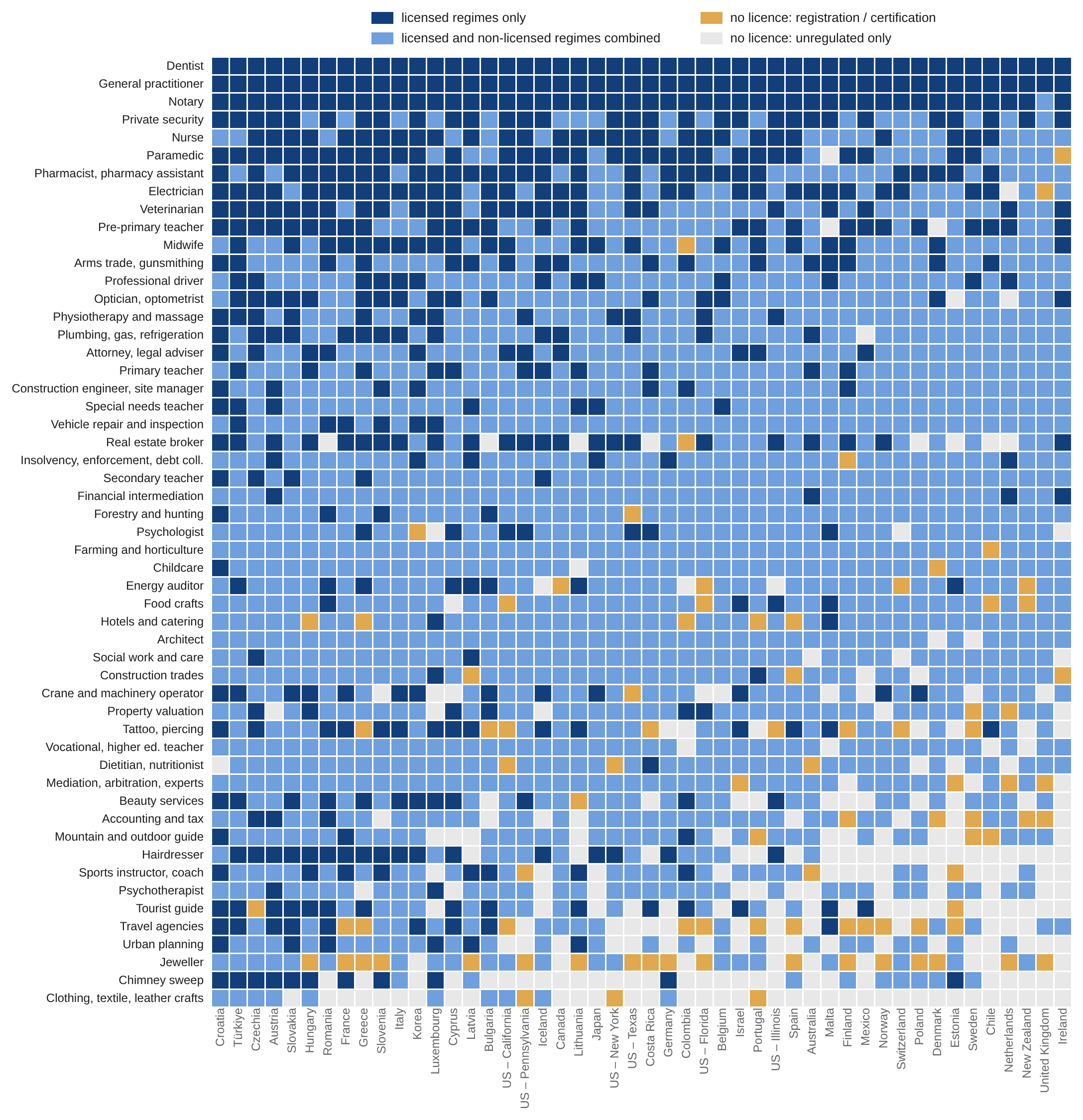}
\end{figure}

In total, the tool identified 6,451 regimes, of which two thirds are licensed and almost 30\% are unregulated. Only 4\% of regimes are classified as registration or certification. This corresponds to roughly 2.5 regimes per average profession × country pair. Almost 22\% of pairs have a single regime: in 11\% of cases this is a license and in 10\% an entirely unregulated activity. Where regimes coexist, the most common situation is that an unregulated regime exists alongside a licensed one (58\% of all pairs). A further 426 pairs (17\%) have several licenses and no unregulated regime.

The map reveals two groups of professions. Seventeen of the 53 professions are at least partly licensed in all 48 jurisdictions. These include physicians, dentists, nurses, pharmacists, veterinarians, teachers, lawyers and notaries, but also, for example, professional drivers, private security services and the sale of weapons. For these professions, there is international consensus (and in many cases obligatory harmonization) that entry should be conditional on authorization. Only dentists and general practitioners and notaries (with one exception) are regulated exclusively by license everywhere. For nurses, pharmacists and veterinarians, roughly half of the jurisdictions have, alongside licensed activities, activities that can be performed without a license.

The difference between the categories ``license only'' and ``license and unregulated regime'' should, however, be interpreted with caution. Whether the tool records an unregulated regime is its own analytical decision: it is supposed to create one where part of the work can be performed legally and independently without authorization, not for employees working under someone else's authorization. In comparable situations, however, it does not always apply this rule entirely consistently. For nurses, pharmacists and veterinarians, the tool recorded an unregulated regime alongside the license in roughly half of the jurisdictions, typically personal care and basic nursing care, auxiliary work in pharmacies, or animal care such as grooming and pet sitting. Similar activities exist practically everywhere, however, so the difference between countries reflects the decisions of the tool rather than differences in regulation.

At the opposite end are professions on which countries differ fundamentally. Clothing, textile and leather crafts are at least partly licensed in 21\% of jurisdictions, chimney sweeps in 42\%, goldsmiths in 44\%, travel agencies in 50\% and hairdressers in 58\%. For goldsmiths and travel agencies, many countries opt for less stringent registration or certification instead of a license (38\% and 25\% of jurisdictions, respectively).

Ireland licenses the fewest professions (66\%), followed by Chile, the Netherlands, Estonia and Sweden (around 75\%). Türkiye licenses all 53 professions at least in part, and Austria, Croatia, Czechia, Italy and Slovakia license 52 (98\%). The successor states of Austria-Hungary (Austria, Czechia, Slovakia, Hungary, Croatia and Slovenia) all license 49 to 52 professions, whereas the Nordic and English-speaking countries dominate the lower end. Beyond these groups, geography explains little: Italy licenses 52 professions but Spain and Portugal 44, Latvia 48 but Estonia 40, and Canada (48) stands apart from the other English-speaking countries. The six US states fall in the middle (45 to 48).

The dataset also describes the qualification tracks. Each track combines three elements: education (level and, where applicable, prescribed field), practical experience and a professional examination. For 4,345 regulated regimes, the tool recorded a total of 9,508 tracks. A typical regulated regime therefore has two tracks, while 43\% have only one and roughly one in ten has five or more. Eight percent of licensed regimes have no track at all; the vast majority of these are permits for a business or an establishment rather than personal licenses.

The most common requirement is education. It is required by 69\% of tracks, with 47\% requiring higher education, and four fifths of the tracks that require education also prescribe the field. A professional examination is required by 44\% of tracks and practical experience by 38\%. Alternative tracks, however, often bypass individual requirements. Education is required without exception, that is, on all tracks, by 56\% of regimes, an examination by 38\% and practical experience by only 22\%. One fifth of regimes even have a track that requires no education, practical experience or examination, apart from a course. Only one tenth of regimes require all three elements simultaneously on every track.

For 28 of the 53 professions, the regulating countries differ fundamentally in whether they require an examination: between 25\% and 75\% of them impose it as an unavoidable condition, while the rest either do not require it at all or allow it to be bypassed through another track. For the remaining 25 professions, it is required by fewer than a quarter of countries; the opposite situation, in which almost all countries would require it, does not occur for any profession. Countries diverge in this way on mandatory practical experience for only 10 professions, and on higher education for 15.

Figure 5 shows this heterogeneity for a single profession, real estate brokerage in the EU member states. Six countries do not regulate it at all. Germany, Portugal and Latvia do have a regulated regime but do not make it conditional on any qualification, only on a clean criminal record or insurance. In Finland and Luxembourg, passing an examination is sufficient. In Cyprus, Austria, Denmark and France, by contrast, the tracks into the regime lead through field-specific education and practical experience. Spain regulates at the regional level: Catalonia and Andalusia have a regulated regime, Valencia requires registration, and the rest of the country has no regulation.

\begin{figure}[htbp]
\centering
\caption{Qualification tracks to real estate brokerage in the EU member states}
\includegraphics[width=\linewidth,height=0.8\textheight,keepaspectratio]{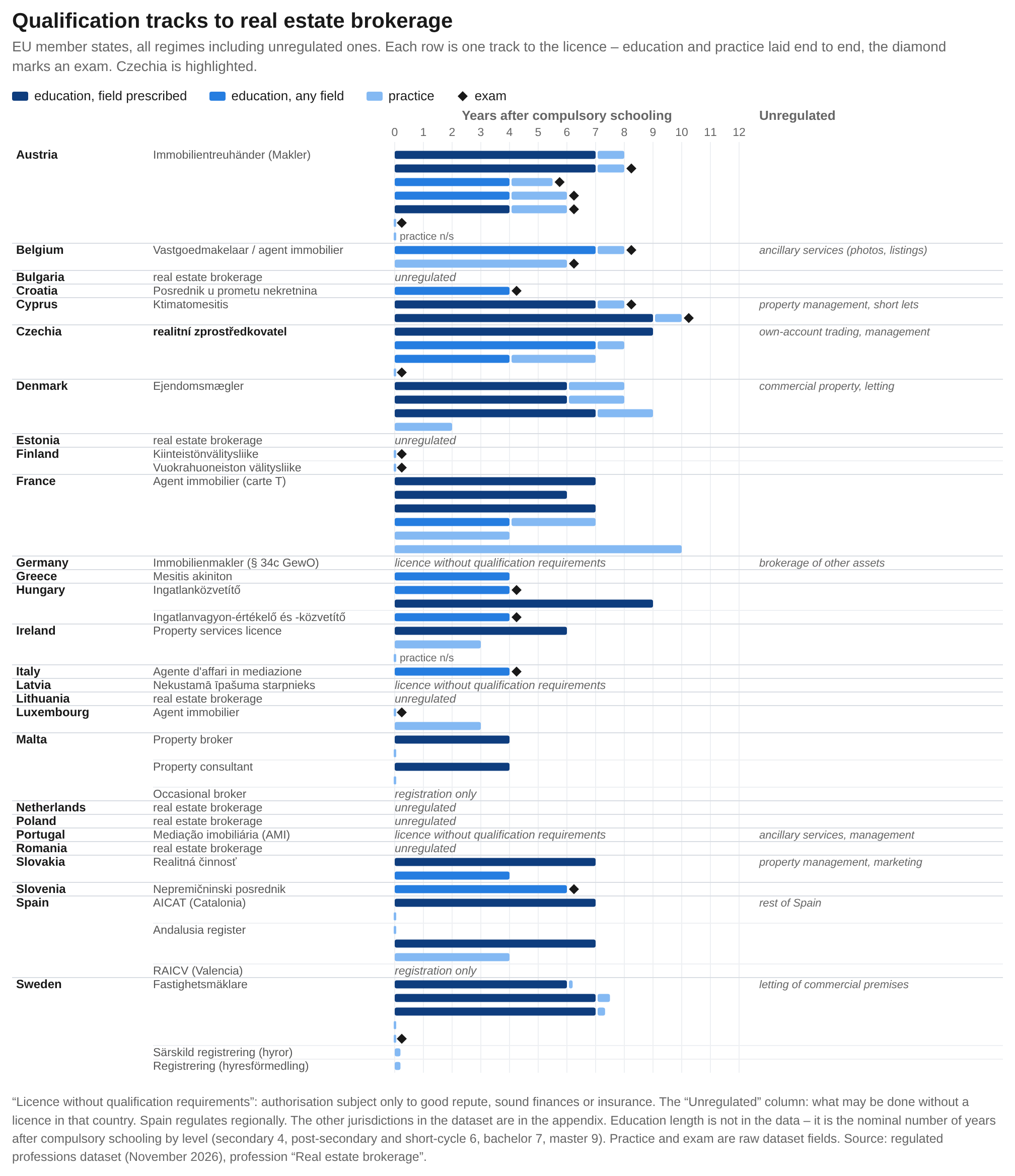}
\end{figure}

The data also make it possible to analyze reserved activities. The tool recorded 20,592 of them in licensed regimes, and only 2\% of licenses have none. A typical profession × jurisdiction pair has seven; one tenth of pairs have no more than two and one tenth have twenty or more. Two activities are reserved for architects in Belgium and 31 in Israel. For general nurses, the number ranges from two activities in Norway and Switzerland to 76 in Czechia and as many as 153 in Canada. The number alone, however, says little about the scope of regulation -- again it is rather an artifact of an agent trying to finish the task.

The real extent of the monopoly enjoyed by license holders is best understood from its boundaries. The data allow this in two dimensions. The first consists of thresholds and constraints -- dedicated fields that the data model provides for determining the extent of the monopoly. An architect or design engineer is often mandatory for buildings that require a permit, but the size from which this applies varies. In Wallonia, it applies to extensions of more than 40 m², in France to buildings of private individuals exceeding 150 m², in Bavaria above 250 m², and in the Canadian province of Ontario only above 600 m² or three stories. A license of the same name thus covers even a garage in one place and only larger buildings in another. For electrical installations, voltage or power rating plays the same role. In France, for example, home charging stations of up to 3.7 kW are not reserved, and in Ontario homeowners may carry out installations of up to 200 A themselves.

The second option is to identify the extent of the monopoly through the boundaries between individual regimes, for example between a regulated and an unregulated one. Legal services provide an illustration. The legal profession is licensed in all 48 jurisdictions, but in many of them the tool found an open market for out-of-court legal advice and the drafting of documents. These include Poland, Slovenia, the Baltic states, the Nordic countries, the Netherlands, Belgium, Spain, the United Kingdom and Switzerland. In Czechia, Hungary, Croatia, Romania and the US states, by contrast, legal advice falls within the monopoly of licensed lawyers.

Similar differences in the conception of regulation recur across many other professions. Countries differ in their approach to:

\begin{itemize}
\item
  accounting services (whether bookkeeping itself is regulated or only auditing, and how tax advice and payroll are treated),
\item
  the valuation of real estate outside the context of court-expert reports,
\item
  wellness massage versus therapeutic rehabilitation,
\item
  plumbing: Ireland, the United Kingdom, the Netherlands, Romania and Bulgaria license only work with gas and leave ordinary plumbing and heating work unregulated. Czechia, Austria, Germany and France license the entire trade,
\item
  psychological counseling outside healthcare: in Germany, the Netherlands, Estonia and Japan, it is unregulated, including psychological testing, and only the title is protected. In Czechia, Romania and Croatia, only coaching and personal development remain unregulated,
\item
  out-of-court debt collection: in many countries this is an unregulated business activity, whereas Austria, Germany, the Netherlands and Latvia require authorization,
\item
  the work of pharmacy assistants: in the Netherlands, Italy and the United Kingdom, it is unregulated under the supervision of a pharmacist; in Czechia, Germany and France, it is regulated,
\item
  the manufacture, dispensing and sale of eyeglasses: in Poland, the Baltic states, Scandinavia and Japan, these are unregulated and only eye examinations are licensed. In Czechia, Austria and Italy, opticians are licensed as well,
\item
  animal care on the margins of veterinary medicine: animal physiotherapy and massage, hoof trimming and equine dentistry are explicitly unregulated in, for example, the United Kingdom, Germany, Denmark, Norway and New Zealand.
\end{itemize}

\section{Output validation}\label{output-validation}

An AI tool is ultimately only as good as the data it produces. Without rigorous validation of the output, it is therefore impossible to say whether it can be used for scalable data collection. Validation serves not only as a one-off assessment of quality: the insight it provides helps to improve the tool further, whether through changes to prompts, data fields and their descriptions or the harness, or through the testing of new language models.

Several requirements follow from this. Validation should not only assess the overall performance of the tool but also show which parts of the output work better and which work worse: an incorrect number of years of practical experience on one qualification track is a different type of error from the omission of a regulatory regime. Errors in the identification of regimes therefore need to be separated from errors in their details. Finally, the entire procedure should be easy to run and to automate, so that it can be used flexibly to test incremental changes as well.

Verifying that the tool works is, however, hindered by a lack of data with which its outputs could be compared. Alternative datasets on occupational regulation do exist (see above), but they are generally coarser than our data model: they cover a limited range of professions or countries, and do not describe individual qualification tracks or reserved activities in the necessary detail.

The second obstacle is the open-ended nature of the data model itself. Much of the information on barriers to entry into an occupation can legitimately be recorded in more than one way. If the tool lists a qualification track through upper secondary school separately from one through vocational education, it should not be penalized for doing so as long as the information is true. Similarly, if it splits a regime from the reference dataset into two, this is not necessarily an error but may be an autonomous analytical decision that there is no point in penalizing.

The level of detail also varies: the same reserved activities can be stated in aggregate or broken down into individual items. Validation must not penalize the tool for using the flexibility that the data model provides. At the same time, a balance must be struck between vagueness (``a physician treats patients'') and excessive specificity (``a physician may prescribe antibiotics for a middle ear infection''). In addition, the boundary between a regime and a specialization, as well as between neighboring professions, is unclear (see Methodology). The output therefore cannot be compared with the reference on a one-to-one basis.

We therefore base the validation on a list of key facts that a good output should contain. We do not test whether the output is identical to the reference but whether it contains these facts and states them correctly. How the output divides regimes and how detailed it is are irrelevant. In this respect, our procedure resembles nugget-based evaluation (Voorhees, 2003; Mayfield et al., 2024; Pradeep et al., 2025), in which humans compile atomic claims that a good output must contain and their presence is then verified.

The price of this flexibility is that the validation does not capture additional information, whether false or merely redundant (see Limitations of the validation). The validation results therefore show how reliably the tool captures what is essential.

To meet the requirements set out above, we created an automated benchmark that can easily be run, for example, after a change to the prompt or the harness, or to test a new model. Its starting point is the ground truth: 18 profession × country pairs in 6 professions and 5 countries (see below). The information in the ground truth can be understood as ``claims about occupational regulation'' in a structured format derived from the data model. These claims are automatically converted into so-called evaluation questions, which are then evaluated against the agent's outputs. Some questions are evaluated deterministically, while others are assessed by a separate language model acting as a judge (LLM-as-a-judge), in our case GPT-6.1 Terra. The output of the validation is a list of evaluation questions indicating whether the particular output of the tool answered as expected.

\subsection{Constructing the ground truth}\label{constructing-the-ground-truth}

The ground truth (reference dataset) is a set of claims compiled from primary sources. It covers the legal professions (lawyer, notary), construction (architect), the health professions (general practitioner, pharmacist) and a personal service (hairdresser). The sample, however, consists mostly of well-known professions in larger countries (Czechia, Germany, Poland, France, the Netherlands) with readily available sources. The results should therefore be read as an upper bound on quality for less common professions and smaller countries. The reference dataset was created by a team of 4 annotators between April and June 2026 (with minor updates until December).

For each defined occupation, the annotators first identify a set of expected regimes. For each of these, they then determine:

\begin{itemize}
\item
  \textbf{Basic metadata on the nature of the regime.} For each regime, they establish the form of the license (\emph{regulation\_type), who the regulated entity is (regulated\_entity),} whether the title is protected \emph{(title\_protection) and whether membership in a chamber or association is mandatory (chamber\_membership\_required}). Where membership is mandatory, the name of the chamber or professional association is also recorded.
\item
  \textbf{Qualification tracks} (regulated regimes only): the required level of education, its field and any requirements for mandatory practical experience or an examination. The reference dataset does not contain all known tracks; some were not included because ordinary candidates do not follow them. We left aside, for example, exceptional tracks for academics and tracks for graduates of fields of study that no longer exist.
\item
  \textbf{Reserved activities} (regulated regimes only)\emph{:} essential activities that are necessary for practicing the occupation and that the general population is prohibited from performing. Reserved activities are listed even where they are shared with other licenses; in Czechia, for example, both notaries and advocates may accept money into escrow.
\end{itemize}

The compilation process was highly iterative. The annotators, who were familiar with the methodology of the data model, first formed a picture of the existing regulation by interacting with commercial AI chatbots and studying the relevant sources, such as legislation, guidelines, professional websites and manuals. At a certain point, they compared their understanding with the outputs of the tool. On several occasions, the tool identified information that the annotators themselves had not found (similarly to the LaborBench benchmark, where the accuracy of the authors' tool increased from 83\% to 92\% once omissions made by the lawyers themselves in the reference data were taken into account; Afane et al., 2026). In such cases, the annotators continued the verification until it was clear that any discrepancy between their view and the model outputs was justified. It was not unusual for the verification of a single pair to take several days or even more than a week. In every case, however, all information in the ground truth has been fully verified against primary sources.

Compiling the ground truth was particularly complicated for reserved activities. The annotators had to deal with a variable level of detail. For the Czech legal profession, for example, the four tested models (see below) listed between 7 and 17 reserved activities: one adhered to the enumeration of legal services in the Act on the Legal Profession, while others separately listed, for instance, the proceedings in which representation by an advocate is mandatory. It was therefore necessary to determine what level of detail is still useful. Often, however, the issue was just a subtle legal distinction. When a general practitioner makes home visits, is this a reserved activity or rather an obligation arising from the provision of care? Do we want to penalize the AI tool for not mentioning it? Or consider the preparation of planning studies by architects: is this something that others are genuinely not allowed to do? Does a ``planning study'' differ legally from an analysis of an area that anyone could prepare? This is a genuinely challenging task for which we often did not find any good solution.

In practice, we often started from the legislative texts and took the activities as the legislation itself words them. Each candidate activity then went through several sanity checks. First, is there a provision that prohibits persons without authorization from performing the activity, or does the legislation merely list what the license holder "is authorized" to do? Second, is the activity a genuine exclusive right, or rather an obligation arising from the provision of the service? Third, is the activity truly reserved in all cases, or can it legally be performed by others, such as employees under supervision or members of other professions? We also sought to avoid having too many items in the ground truth and therefore merged them into larger logical units. This also increases the probability of a "hit" by the AI tool, while the validation does not penalize more detailed output. Where a specific boundary of the reservation exists, however, we test it separately. Perhaps the most important criterion for including an activity was ultimately a subjective test: does the absence of this activity from the output mean that the agentic tool has clearly failed to describe the basic framework of the license?

Even a reference dataset compiled in this way cannot be considered flawless. While the individual claims have been rigorously verified against primary sources, the decision on what to include in the dataset rested on the judgment of the annotators. The main risk therefore lies not in false information but in the selection decisions: which activities are so essential that a good output must contain them, how broad the units into which they are merged should be, and which qualification tracks are still relevant to present-day candidates. In borderline cases, another annotator might have chosen differently.

The reference dataset has a structure similar to that of the tool's output, as both are based on the same data model. Each completed field of the reference dataset can therefore be automatically converted into an evaluation question according to a fixed template (abridged versions of the templates are given in Table 1 below; the exact wording is available in the source code of the tool). The questions are then evaluated against the tool's output for the given profession × country pair. For fields with fixed values, such as the type of regulation or mandatory chamber membership, a simple comparison is sufficient. For others, such as whether the output contains a given qualification track or reserved activity, the decision is made by a language model acting as a judge. The result for each pair is a list of questions with verdicts, which can be further aggregated by profession, country or part of the data model.

The individual questions are assigned to categories according to the area they measure. Each category corresponds to one of the key parts of the data model:

\begin{itemize}
\item
  \textbf{Regulatory regimes}: verifies whether the output contains all expected regimes.
\item
  \textbf{Mechanism of regulation}: concerns the general characteristics of the regime, namely the form of regulation, whether the authorization is held by an individual or a business, protection of the professional title, mandatory chamber membership and regulated specializations.
\item
  \textbf{Qualification tracks}: verifies whether the tool identifies specific tracks to authorization with the correct education, practical experience and examination requirements.
\item
  \textbf{Reserved activities}: concerns the activities that may be performed with the authorization, including the thresholds and conditions of the reservation.
\item
  \textbf{Other entry requirements}: covers the remaining conditions for entry into the profession, such as a clean criminal record, liability insurance, medical fitness, chamber fees and authorization fees.
\end{itemize}

\subsection{Assessing the correctness of model outputs}\label{assessing-the-correctness-of-model-outputs}

Once both the ground truth and the tool's outputs are available, they can be compared. The validation procedure proceeds pair by pair and assesses in two phases whether the information in the outputs matches that expected by the ground truth. In the first phase, the LLM judge verifies that the given output contains all expected regimes and passes to the validation system a mapping between the regimes in the output and those in the ground truth. If an expected regime has been found, the second phase evaluates the detailed questions that test the content of the individual regimes and their characteristics.

This procedure makes it possible to distinguish two different types of failure: failure to identify all relevant regimes and failure to determine their detailed characteristics correctly. If the tool did not find radca\_prawny among Polish legal services, there would be no point in testing whether it had correctly identified the required number of years of practical experience for that regime. Doing so would unnecessarily lower the model's score for qualification tracks, even though the error occurred in the identification of regulatory regimes.

Table 1 shows exactly how the evaluation questions are created. The questions are generated from the reference dataset deterministically according to fixed templates. All questions are formulated as claims contained in the reference data, and the expected answer is ``yes''. The exception is the question on mandatory chamber membership, for which the expected answer takes the reference value.

{
\begin{longtable}[]{@{}
  >{\raggedright\arraybackslash}p{(\linewidth - 8\tabcolsep) * \real{0.1512}}
  >{\raggedright\arraybackslash}p{(\linewidth - 8\tabcolsep) * \real{0.3962}}
  >{\raggedright\arraybackslash}p{(\linewidth - 8\tabcolsep) * \real{0.2107}}
  >{\centering\arraybackslash}p{(\linewidth - 8\tabcolsep) * \real{0.1231}}
  >{\centering\arraybackslash}p{(\linewidth - 8\tabcolsep) * \real{0.1188}}@{}}
\caption*{Table 1: Exact content of the evaluation questions}\\
\toprule\noalign{}
\begin{minipage}[b]{\linewidth}\centering
\textbf{Category}
\end{minipage} & \begin{minipage}[b]{\linewidth}\centering
\textbf{Question (abridged)}
\end{minipage} & \begin{minipage}[b]{\linewidth}\centering
\textbf{When the question is generated}
\end{minipage} & \begin{minipage}[b]{\linewidth}\centering
\textbf{Evaluation}
\end{minipage} & \begin{minipage}[b]{\linewidth}\centering
\textbf{Questions (pairs)}
\end{minipage} \\
\midrule\noalign{}
\endfirsthead
\toprule\noalign{}
\begin{minipage}[b]{\linewidth}\centering
\textbf{Category}
\end{minipage} & \begin{minipage}[b]{\linewidth}\centering
\textbf{Question (abridged)}
\end{minipage} & \begin{minipage}[b]{\linewidth}\centering
\textbf{When the question is generated}
\end{minipage} & \begin{minipage}[b]{\linewidth}\centering
\textbf{Evaluation}
\end{minipage} & \begin{minipage}[b]{\linewidth}\centering
\textbf{Questions (pairs)}
\end{minipage} \\
\midrule\noalign{}
\endhead
\bottomrule\noalign{}
\endlastfoot
\textbf{Regulatory regimes (23)} & Does the output contain regime X or its substantive equivalent? & 1× per regime & LLM & 23 (18) \\
\multirow{7}{=}{\textbf{Mechanism of regulation (99)}} & Is the type of regulation of regime X ``automatic license'' / ``discretionary license'' / ``unregulated''? & 1× per regime & exact match & 23 (18) \\*
& Is the authorization held by an individual or a business? & 1× per regulated regime & exact match & 20 (16) \\*
& Is chamber membership mandatory? & 1× per regulated regime & exact match & 20 (16) \\*
& Is the chamber named X (or similar)? & for regimes with mandatory membership & LLM & 18 (15) \\*
& Is the professional title protected? & for regimes with title protection & exact match & 9 (7) \\*
& Is X listed as a specialization of the regime? & 1× per specialization & LLM & 7 (2) \\*
& Does the description of the authorization process correspond to that in the ground truth? & regulation\_\allowbreak{}type == discretionary & LLM & 2 (2) \\
\textbf{Qualification tracks (48)} & Does the output contain track X (or an equivalent under a different name) with all its requirements: level (ISCED) and field of education, length of practical experience, examination? & 1× per track & LLM & 48 (16) \\
\multirow{4}{=}{\textbf{Reserved activities (74)}} & Is activity X listed as reserved? & 1× per activity & LLM & 61 (16) \\*
& Is the reservation of activity X limited by threshold Y (e.g. building size)? & for activities with a threshold & LLM & 5 (2) \\*
& Is the reservation of activity X subject to condition Y? & for activities with a condition & LLM & 4 (2) \\*
& Is activity X assigned to specialization Y? & where the reservation differs by specialization & LLM & 4 (1) \\
\multirow{4}{=}{\textbf{Other entry requirements (56)}} & Do the entry requirements include item X from the enumerated list (clean criminal record, liability insurance, medical fitness, oath, ...)? & 1× per item & contains & 41 (12) \\*
& Is there a requirement outside the enumerated list that corresponds to X (e.g. full legal capacity)? & 1× per item & LLM & 4 (3) \\*
& Is the annual chamber fee approximately EUR X? & where the fee is known & ±15\% & 8 (6) \\*
& Is the one-off authorization fee approximately EUR X? & where the fee is known & ±15\% & 3 (3) \\
\end{longtable}
}

Each field of the data model has its own template, and a question is generated only if the annotators completed the field in the reference dataset. The number of questions therefore varies considerably between pairs. It is lowest for hairdressers in the Netherlands and Poland, where the activity is not regulated and only the existence and type of the regime are tested (2 questions). It is highest for architects in Poland, where there are two regimes with a number of qualification tracks (44 questions). The median is 14 questions per pair.

\subsection{Validation results}\label{validation-results}

The validation covered all 18 pairs of the reference dataset, i.e. 300 evaluation questions. We ran the research phase of the tool with four language models: the default model, Claude Sonnet 5.5, and three models of the GPT-6 series (GPT-6.2 Sol, GPT-6.1 Terra and GPT-6 Luna). In all cases, the report was converted into the data schema by Claude Sonnet 5.5. Differences between the models therefore primarily reflect the quality of the research rather than of the structuring.

We ran the validation twice for each model to check the stability of the LLM judge. Between the two runs, the judge changed its verdict on one to three of the 300 questions, all of them on reserved activities. The changes partly cancelled out: the overall result for Claude Sonnet 5.5 was identical in both runs, and for the other three models it differed by one question (0.3 percentage points). Table 2 reports the average of both runs. The overall figure is the share of all questions, so pairs with a larger number of questions (typically architects in Poland) carry greater weight.

{
\begin{longtable}[]{@{}
  >{\raggedright\arraybackslash}p{(\linewidth - 10\tabcolsep) * \real{0.2759}}
  >{\centering\arraybackslash}p{(\linewidth - 10\tabcolsep) * \real{0.1104}}
  >{\centering\arraybackslash}p{(\linewidth - 10\tabcolsep) * \real{0.1534}}
  >{\centering\arraybackslash}p{(\linewidth - 10\tabcolsep) * \real{0.1534}}
  >{\centering\arraybackslash}p{(\linewidth - 10\tabcolsep) * \real{0.1534}}
  >{\centering\arraybackslash}p{(\linewidth - 10\tabcolsep) * \real{0.1534}}@{}}
\caption*{Table 2: Share of correctly answered evaluation questions by category and model}\\
\toprule\noalign{}
\begin{minipage}[b]{\linewidth}\raggedright
\textbf{Category}
\end{minipage} & \begin{minipage}[b]{\linewidth}\centering
\textbf{N}
\end{minipage} & \begin{minipage}[b]{\linewidth}\centering
\textbf{Claude Sonnet 5.5}
\end{minipage} & \begin{minipage}[b]{\linewidth}\centering
\textbf{GPT-6.2 Sol}
\end{minipage} & \begin{minipage}[b]{\linewidth}\centering
\textbf{GPT-6.1 Terra}
\end{minipage} & \begin{minipage}[b]{\linewidth}\centering
\textbf{GPT-6 Luna}
\end{minipage} \\
\midrule\noalign{}
\endfirsthead
\toprule\noalign{}
\begin{minipage}[b]{\linewidth}\raggedright
\textbf{Category}
\end{minipage} & \begin{minipage}[b]{\linewidth}\centering
\textbf{N}
\end{minipage} & \begin{minipage}[b]{\linewidth}\centering
\textbf{Claude Sonnet 5.5}
\end{minipage} & \begin{minipage}[b]{\linewidth}\centering
\textbf{GPT-6.2 Sol}
\end{minipage} & \begin{minipage}[b]{\linewidth}\centering
\textbf{GPT-6.1 Terra}
\end{minipage} & \begin{minipage}[b]{\linewidth}\centering
\textbf{GPT-6 Luna}
\end{minipage} \\
\midrule\noalign{}
\endhead
\bottomrule\noalign{}
\endlastfoot
Regulatory regimes & 23 & 100\% & 100\% & 100\% & 96\% \\*
Mechanism of regulation & 99 & 95\% & 93\% & 90\% & 94\% \\*
Qualification tracks & 48 & 92\% & 75\% & 75\% & 55\% \\*
Reserved activities & 74 & 85\% & 79\% & 74\% & 55\% \\*
Other entry requirements & 56 & 84\% & 73\% & 80\% & 61\% \\*
\textbf{Total} & \textbf{300} & \textbf{90\%} & \textbf{84\%} & \textbf{83\%} & \textbf{72\%} \\*
\end{longtable}
}

\emph{Note: Share of evaluated questions, average of two runs. For GPT-6 Luna, 8 questions were not evaluated because the model did not find the regime to which they relate (see below).}

With the Claude Sonnet 5.5, the tool answers 90\% of the questions correctly. The results, however, differ across categories. The tool captures the skeleton of regulation, that is, which regulatory regimes exist in a profession and by what mechanism they are regulated, almost flawlessly (100\% and 95\%, respectively). Accuracy is somewhat lower for qualification tracks, reserved activities and other entry requirements. A retrospective review of all 29 errors made by Sonnet 5.5 showed that in 17 cases the correct information is missing from the research report (report.md) as well, which points to a problem of information retrieval; in the remaining cases, the report contains the information and the error arose only when it was classified or recorded.

\subsubsection{Results by part of the data model}\label{results-by-part-of-the-data-model}

\textbf{Regulatory regimes.} Three of the four models found all 23 expected regimes. GPT-6 Luna missed only one: it described the head pharmacist in Czechia as a special condition within the pharmacist regime rather than as a separate regime. As a result, eight follow-up questions relating to this regime were excluded. For the other models, the two-phase evaluation (first the regimes, then their content) did not exclude any questions, and the results in the remaining categories are directly comparable across these models.

\textbf{Mechanism of regulation.} Sonnet 5.5 made errors in 5 of 99 questions. The other models perform similarly in this category (90--94\%). None of Sonnet's errors stem from a failure to find information; they are problems of interpretation, in which the tool found the information but recorded it in a different field than the reference data expected:

\begin{itemize}
\item
  For general practitioners in Germany, the tool classified the granting of the Approbation as discretionary, although applicants who meet the conditions are legally entitled to it.
\item
  For the head pharmacist in Czechia, it identified the individual as the regulated entity, whereas the reference data are based on the fact that a pharmacy cannot be operated without a ``head''.
\item
  For pharmacists in Germany, it listed the state chamber of pharmacists (Landesapothekerkammer) but did not mention the federal one.
\item
  The remaining two errors concern specializations. For architects in Czechia, the tool mentioned the subspecialization for the territorial system of ecological stability only in a note; for architects in Germany, it did not list spatial planning.
\end{itemize}

\textbf{Qualification tracks.} The evaluation question concerns the track as a whole: for it to be answered positively, the output must contain a track with the correct combination of level and field of education, length of practical experience and examination. Sonnet 5.5 succeeded in 44 of 48 cases. The errors mostly concern the length of practical experience and the classification of the examination:

\begin{itemize}
\item
  For the exceptional track to the authorization of architects in Czechia (without higher education), the requirement of ten years of practical experience is missing.
\item
  For the radca prawny regime in Poland, the tool states three instead of four years of practical experience.
\item
  For notaries in France, the tool describes the internal track (nine years of practice in a notarial office) as also requiring a notarial diploma, whereas the reference data contain no education requirement.
\item
  For hairdressers in Czechia, it described the retraining track correctly but did not classify the final examination of the course as a professional examination.
\end{itemize}

The differences between the models are largest in this category (55--92\%).

\textbf{Reserved activities.} Sonnet 5.5 listed 52 of the 61 expected reserved activities (85\%) and also captured almost all of the tested reservation thresholds (e.g. the building size above which the involvement of an architect is mandatory). Five of the nine activities not found relate to a single regime, the Polish primary care physician (lekarz POZ), for which the tool did not list any reserved activity. The error is therefore concentrated in one place rather than being a widespread problem. The other models achieve 55--79\% and are considerably weaker on reservation thresholds and conditions.

\textbf{Other entry requirements.} The tool states the requirements from the enumerated list (clean criminal record, insurance, medical fitness, etc.) in 84\% of cases. It most often omits the clean criminal record for architects and liability insurance for general practitioners. It determines annual chamber fees and authorization fees to within ±15\% in most cases (9 of 11).

\subsubsection{Comparison of models}\label{comparison-of-models}

Claude Sonnet 5.5 achieves the highest score in all categories. It is followed by GPT-6.2 Sol and GPT-6.1 Terra with comparable results (84\% and 83\%, respectively) and, at a distance, by GPT-6 Luna (72\%). The differences between the models are not evenly distributed. For regimes and the mechanism of regulation, all models achieve 90--100\%; the decisive differences arise in qualification tracks (55--92\%) and reserved activities (55--85\%). All the models tested thus have a basic command of how a profession is regulated. They differ in their ability to find detailed provisions and interpret them correctly.

\subsubsection{Differences between professions and countries}\label{differences-between-professions-and-countries}

Accuracy varies considerably between professions. With Sonnet 5.5, legal services (lawyers, notaries) and hairdressing both reach 97\%, architecture 89\% and the health professions 81\%. For the GPT-6 models, by contrast, architecture is the weakest (59--68\%). The worst individual pair for Sonnet is general practitioners in Poland (56\%), which reflects the missing list of reserved activities for the lekarz POZ regime.

The results for individual pairs should be interpreted with caution. The number of questions per pair ranges from 2 (hairdressers in the Netherlands and Poland, where the activity is not regulated) to 44 (architects in Poland), so a single error can shift the result for a pair considerably.

\subsubsection{Limitations of the validation}\label{limitations-of-the-validation}

The validation verifies whether the output contains the essential facts from the reference data. Several properties of the output, however, are not captured in this way.

The validation does not cover additional information. We originally intended to test also whether the output contains elements that are absent from the reference data. In practice, however, it proved difficult to distinguish a genuine error from a legitimate extension. Sometimes the models tend to add unnecessary information. Models try "not to forget anything" and would rather add something extra, even at the cost of accuracy, than risk omitting something essential. For hairdressers in Czechia, for example, the tool listed a separate unregulated regime for hair braiding alongside the regulated trade. The reference data did not contain such a regime, but it is not clear whether this is an error or whether the tool captured a marginal market segment that the annotators had not considered. Similarly, we abandoned questions on specific false claims, such as whether a general practitioner may dispense prescription medicines. The tool hardly ever makes this type of error, so such questions would artificially improve the result rather than reveal weaknesses.

The validation assesses each pair separately and therefore does not test whether the tool makes consistent analytical decisions in comparable situations across countries, such as whether to set apart an unregulated regime. Yet such decisions drive some of the indicators in the Description of the dataset, notably the distinction between ``license only'' and ``license and unregulated regime''.

Third, the validation does not test the extent to which the tool respects the delimitation of an occupation from neighboring professions, for example whether it refrains from including spatial planners under architects.

Finally, existing datasets such as the OECD PMR, KRRC or License to Work offer a promising way to extend the validation well beyond our sample. They cover many more professions and jurisdictions and, although coarser than our data model, could serve as a ground truth at least for the basic question of whether a profession is licensed and perhaps some qualification track. Because our data are more detailed, the tool's output can in principle be converted to their delimitation of professions and their concept of a license. Discrepancies would have to be resolved case by case, since these datasets cannot be assumed to be free of errors either, but such a comparison could then improve both our tool and the existing data.

\section{Conclusions}\label{conclusions}

The initial question of this paper was whether AI agents can replace human annotators in collecting data on occupational regulation. The answer is a cautious yes. With the default model, the tool answered 90\% of the evaluation questions correctly. It captures the skeleton of regulation, that is, which regulatory regimes exist in a profession and by what mechanism they are regulated, almost flawlessly (100\% and 95\%, respectively). For the more detailed parts of the data model, namely qualification tracks, reserved activities and other entry requirements, accuracy ranges between 84\% and 92\%.

Such results can be achieved at a fraction of the cost of manual collection. This does not, of course, mean that it was free: developing the tool and compiling the reference data occupied a four-member team for several months. Costs have nevertheless fallen radically, and their structure has changed: the bulk consists of fixed costs of development and validation, while the marginal cost of analyzing an additional pair is negligible. The measurement of regulation is thus changing from a one-off project lasting several years into a tool that can be used repeatedly and at relatively low cost.

Already at this stage, the output of the tool can be used to identify opportunities for regulatory simplification. It may detect professions licensed domestically but left unregulated in comparator countries, qualification tracks that are more demanding than elsewhere, and countries where the reserved monopoly is shifted more towards unregulated regimes. We have already used the tool in this way in the Czech context.

Retrieval of information from the web seems to be working relatively well. Our benchmark is arguably close to saturation. During the compilation of the reference data, the tool repeatedly found information that the annotators themselves had overlooked. And even in several questions that ended with errors, the problem is clearly not about availability of information.

Difficulties arise with borderline cases that have to be assigned to abstract and not fully established categories of the data model. The tool classified the granting of the German Approbation as discretionary, although applicants who meet the conditions are entitled to it. A weaker model described the head pharmacist in Czechia as a condition within the pharmacist regime rather than as a separate regime. The boundary between a regime and a specialization, or between neighboring professions, is similarly ambiguous. The more detailed the data model, the more such decisions the tool has to make.

We are aiming at a moving target. The high complexity of the data model was partly driven by the need to compensate for the agentic capabilities of previous models. What may look like over-engineering served an important purpose at the time: the detailed schema was not only the structure of the output but also part of the harness that pushed the model to search for the right information.

As models become more capable, this guidance may be needed less, whereas the room for interpretation remains. It may therefore be beneficial to impose less structure on the output and to leave hard classification decisions for later. Whether a license is ``discretionary'' (that is, whether the authority has discretion beyond checking formal requirements) is one example: instead of asking the tool to decide this during the research, it could be asked to describe the licensing process, and the classification could be made afterwards. At the same time, the basic skeleton is genuinely useful and models understand it well: the regulatory regime, the qualification track, the reserved activity, and whether a particular regime is regulated.

The benefit of our approach is that mistakes, such as omitted information or a wrongly assigned data field, can be fixed relatively cheaply. It is possible to extend the data with an entirely new targeted search or with an adjustment of the data model. Corrections and extensions can be made within days, so the dataset is better understood not as a fixed, one-off artifact but as the current output of a pipeline that can be re-run whenever the data model, the models or the sources change.

The dataset contains more than six thousand regulatory regimes and more than twenty thousand reserved activities, often described in free text and at varying levels of detail. A human can hardly grasp it, and only part of it converts straightforwardly into tables and indicators. Language models can work with such data at scale, but this adds another link to the chain, with the same questions of reliability as those addressed in this paper. Validation must therefore not be skipped at this stage either, and the reference data and the automated benchmark are as valuable an output as the dataset itself.

How much of this approach is needed depends on the task. For simple questions concerning a single profession, a pipeline or a detailed data model is unnecessary: an ordinary chatbot with a well-formulated question, together with verification of the key conclusions is sufficient.

For policymaking, the demands on accuracy are often lower than they might seem. The approach mainly serves to identify candidates for simplification, and only the final recommendation needs to be verified. If the data show, for example, that legal advice cannot be provided in Czechia without an advocate's license whereas in many other countries it can, it is enough to verify the Czech rules and those of several comparator countries. The argument holds even if the actual number of such countries is lower than the dataset indicates, so partial errors in individual data points carry over into the recommendation only to a limited extent.

Quantification is more demanding. Some findings, such as the scope of reserved activities, are difficult to convert into comparable indicators. One possible approach, which we have not tested, is to use a language model to select borderline activities that are reserved in some countries and unregulated in others, and to compare countries against this common set. In any case, indicators must be interpreted with an awareness of how the data are produced. Only with such indicators will it be possible to follow up with economic research, for example by estimating the effects of individual regulatory instruments on prices, wages or employment.

A similar approach could be applied in other domains. For it to work, three conditions must be met. First, the necessary information must be available on the web or in other scalable and accessible sources. Second, language models must be able to gather the relevant information, which this paper confirms in the case of legislative texts. Third, it must be possible to define clearly both the inputs (for example, the list of units to be analyzed) and the outputs (the data model). In the regulatory domain, many topics meet these conditions, for example product regulation, building permits, zoning plans, or gold-plating in the transposition of higher-level law into local legislation.

Outside the regulatory domain, the method is applicable wherever data are currently produced by manually searching for publicly available information. Examples of data that could be collected in this way include:

\begin{itemize}
\item
  Company profiles from public websites: technologies, prices
\item
  Price lists for complex services (e.g. in the financial sector)
\item
  School curricula
\item
  Actual implementation of the strategic plans of regions and municipalities, subsidy programs, etc.
\item
  The form and criteria of admission procedures at universities and secondary schools
\item
  Warranty, complaint and return policies of online stores
\item
  Municipal data: contracts, public procurement and investment, subsidy programs
\end{itemize}

The tool presented in this paper offers a way to remove a genuine bottleneck of simplification efforts. The mere existence of data may already have an influence: the World Bank's Doing Business ranking changed the behavior of states (Doshi, Kelley \& Simmons, 2019). Unfortunately, data alone are not a sufficient condition for change. First and foremost, data need to be turned into evidence on what works and how. But even such evidence will not remove important barriers to simplification, because the benefits of regulation are concentrated while its costs are dispersed. Legal traditions and other policy factors such as links to educational systems may further reinforce these barriers. It will also take time until data created by artificial intelligence earn sufficient trust. Whether and how the existence of such data will be reflected in regulation will become clear only in the years to come.

\section{Acknowledgments}\label{acknowledgments}

We thank everyone who worked on the regulated professions project at the Government Analytical Unit: Šimon Vydra, Lucie Zapletalová, Bruno Baránek, Jakub Mirovský, Kateřina Hudáčová, David Morávek and Dominik Hajduk.

The views expressed in this paper are those of the authors and do not necessarily represent the official position of the Office of the Government of the Czech Republic.

\section{References}\label{references}
{\setlength{\parindent}{0pt}\setlength{\parskip}{0.5\baselineskip}

Afane, M., Hariri, E., Ouyang, D., \& Ho, D. E. (2026). \emph{Benchmarking legal RAG: The promise and limits of AI statutory surveys} (arXiv:2603.03300). arXiv. \url{https://doi.org/10.48550/arXiv.2603.03300}

Afonso, S., Galiani, S., Gálvez, R. H., \& Sosa, R. A. (2026). \emph{Deep research on a loop: Using AI agents to construct economic datasets} (NBER Working Paper No. 35188). National Bureau of Economic Research.

Angrist, J. D., \& Guryan, J. (2008). Does teacher testing raise teacher quality? Evidence from state certification requirements. \emph{Economics of Education Review, 27}(5), 483--503. \url{https://doi.org/10.1016/j.econedurev.2007.03.002}

Bambalaite, I., Nicoletti, G., \& von Rueden, C. (2020). \emph{Occupational entry regulations and their effects on productivity in services: Firm-level evidence} (OECD Economics Department Working Papers No. 1605). OECD Publishing.

Barrios, J. M. (2022). Occupational licensing and accountant quality: Evidence from the 150-hour rule. \emph{Journal of Accounting Research, 60}(1), 3--43. \url{https://doi.org/10.1111/1475-679X.12408}

Blair, P. Q., \& Chung, B. W. (2019). How much of barrier to entry is occupational licensing? \emph{British Journal of Industrial Relations, 57}(4), 919--943. \url{https://doi.org/10.1111/bjir.12470}

Doshi, R., Kelley, J. G., \& Simmons, B. A. (2019). The power of ranking: The Ease of Doing Business indicator and global regulatory behavior. \emph{International Organization, 73}(3), 611--643. \url{https://doi.org/10.1017/S0020818319000158}

Fan, Y., Ni, J., Merane, J., Tian, Y., Hermstrüwer, Y., Huang, Y., Akhtar, M., Salimbeni, E., Geering, F., Dreyer, O., Brunner, D., Leippold, M., Sachan, M., Stremitzer, A., Engel, C., Ash, E., \& Niklaus, J. (2026). LEXam: Benchmarking legal reasoning on 340 law exams. In \emph{Proceedings of the Fourteenth International Conference on Learning Representations (ICLR 2026)}.

Farronato, C., Fradkin, A., Larsen, B. J., \& Brynjolfsson, E. (2024). Consumer protection in an online world: An analysis of occupational licensing. \emph{American Economic Journal: Applied Economics, 16}(3), 549--579. \url{https://doi.org/10.1257/app.20210716}

Friedman, M. (1962). \emph{Capitalism and freedom}. University of Chicago Press.

Gittleman, M., Klee, M. A., \& Kleiner, M. M. (2018). Analyzing the labor market outcomes of occupational licensing. \emph{Industrial Relations, 57}(1), 57--100. \url{https://doi.org/10.1111/irel.12200}

Kleiner, M. M., \& Krueger, A. B. (2013). Analyzing the extent and influence of occupational licensing on the labor market. \emph{Journal of Labor Economics, 31}(S1), S173--S202. \url{https://doi.org/10.1086/669060}

Kleiner, M. M., Marier, A., Park, K. W., \& Wing, C. (2016). Relaxing occupational licensing requirements: Analyzing wages and prices for a medical service. \emph{Journal of Law and Economics, 59}(2), 261--291. \url{https://doi.org/10.1086/688093}

Kleiner, M. M., \& Soltas, E. J. (2023). A welfare analysis of occupational licensing in U.S. states. \emph{Review of Economic Studies, 90}(5), 2481--2516. \url{https://doi.org/10.1093/restud/rdad015}

Kleiner, M. M., \& Vorotnikov, E. S. (2018). \emph{At what co\$t? State and national estimates of the economic costs of occupational licensing}. Institute for Justice. \url{https://ij.org/report/at-what-cost/}

Knepper, L., Deyo, D., Sweetland, K., Tiezzi, J., \& Mena, A. (2022). \emph{License to work: A national study of burdens from occupational licensing} (3rd ed.). Institute for Justice. \url{https://ij.org/report/license-to-work-3/}

Koumenta, M., \& Pagliero, M. (2019). Occupational regulation in the European Union: Coverage and wage effects. \emph{British Journal of Industrial Relations, 57}(4), 818--849. \url{https://doi.org/10.1111/bjir.12441}

Kwa, T., West, B., Becker, J., Deng, A., Garcia, K., Hasin, M., Jawhar, S., Kinniment, M., Rush, N., Von Arx, S., Bloom, R., Broadley, T., Du, H., Goodrich, B., Jurkovic, N., Miles, L. H., Nix, S., Lin, T., Painter, C., \ldots{} Chan, L. (2025). Measuring AI ability to complete long software tasks. In \emph{Advances in Neural Information Processing Systems 38 (NeurIPS 2025)}. \url{https://doi.org/10.48550/arXiv.2503.14499}

Larsen, B., Ju, Z., Kapor, A., \& Yu, C. (2020). \emph{The effect of occupational licensing stringency on the teacher quality distribution} (NBER Working Paper No. 28158). National Bureau of Economic Research.

Magesh, V., Surani, F., Dahl, M., Suzgun, M., Manning, C. D., \& Ho, D. E. (2025). Hallucination-free? Assessing the reliability of leading AI legal research tools. \emph{Journal of Empirical Legal Studies, 22}(2), 216--242. \url{https://doi.org/10.1111/jels.12413}

Mayfield, J., Yang, E., Lawrie, D., MacAvaney, S., McNamee, P., Oard, D. W., Soldaini, L., Soboroff, I., Weller, O., Kayi, E., Sanders, K., Mason, M., \& Hibbler, N. (2024). On the evaluation of machine-generated reports. In \emph{Proceedings of the 47th International ACM SIGIR Conference on Research and Development in Information Retrieval}. ACM. \url{https://doi.org/10.1145/3626772.3657846}

METR. (2026). \emph{Time horizon 1.1}. \url{https://metr.org/blog/2026-1-29-time-horizon-1-1}

Norris, C., Timmons, E., Kelley, E., \& Carneal, T. (2024). Introducing a new state-level occupational licensing requirement database. \emph{Journal of Entrepreneurship and Public Policy, 13}(2), 182--199. \url{https://doi.org/10.1108/JEPP-05-2023-0047}

Olson, M. (1965). \emph{The logic of collective action: Public goods and the theory of groups}. Harvard University Press.

Pagliero, M. (2011). What is the objective of professional licensing? Evidence from the US market for lawyers. \emph{International Journal of Industrial Organization, 29}(4), 473--483. \url{https://doi.org/10.1016/j.ijindorg.2010.09.002}

Pradeep, R., Thakur, N., Upadhyay, S., Campos, D., Craswell, N., Soboroff, I., Dang, H. T., \& Lin, J. (2025). The great nugget recall: Automating fact extraction and RAG evaluation with large language models. In \emph{Proceedings of the 48th International ACM SIGIR Conference on Research and Development in Information Retrieval} (pp. 180--190). ACM. \url{https://doi.org/10.1145/3726302.3730090}

Stanford HAI. (2026). \emph{The 2026 AI Index report}. Stanford Institute for Human-Centered Artificial Intelligence. \url{https://hai.stanford.edu/ai-index/2026-ai-index-report}

Stigler, G. J. (1971). The theory of economic regulation. \emph{Bell Journal of Economics and Management Science, 2}(1), 3--21. \url{https://doi.org/10.2307/3003160}

Taranukhin, M., \& Shwartz, V. (2026). Position: Legal LLM hallucination should be evaluated as failure of legal warrant. In \emph{Proceedings of the AI for Law Workshop at ICML 2026} (Proceedings of Machine Learning Research, Vol. 356, pp. 621--637). PMLR.

U.S. Bureau of Labor Statistics. (2026). \emph{Certification and licensing status of the employed by occupation, 2025 annual averages} (Current Population Survey, Table 53). \url{https://www.bls.gov/cps/cpsaat53.htm}

U.S. Department of the Treasury Office of Economic Policy, Council of Economic Advisers, \& U.S. Department of Labor. (2015). \emph{Occupational licensing: A framework for policymakers}. The White House.

Vals AI. (2025). \emph{Vals Legal AI Report: Legal research}. \url{https://www.vals.ai/industry-reports/vlair-10-14-25}

Vals AI. (2026a). \emph{LegalBench} {[}Benchmark leaderboard{]}. Retrieved December 17, 2026, from \url{https://www.vals.ai/benchmarks/legal_bench}

Vals AI. (2026b). \emph{Legal Research Bench} {[}Benchmark leaderboard{]}. Retrieved December 17, 2026, from \url{https://www.vals.ai/benchmarks/legal_research}

Vitale, C., \& Bitetti, R. (2026). \emph{Rethinking professional services regulation: New evidence from the OECD Product Market Regulation indicators} (OECD Economics Department Working Papers No. 1865). OECD Publishing. \url{https://doi.org/10.1787/b339b1dc-en}

von Rueden, C., \& Bambalaite, I. (2020). \emph{Measuring occupational entry regulations: A new OECD approach} (OECD Economics Department Working Papers No. 1606). OECD Publishing.

Voorhees, E. M. (2003). Overview of the TREC 2003 question answering track. In E. M. Voorhees \& L. P. Buckland (Eds.), \emph{The Twelfth Text REtrieval Conference (TREC 2003)} (NIST Special Publication 500-255, pp. 54--68). National Institute of Standards and Technology.

Wilson, R., Weets, C. M., Rosner, A., \& Katz, R. (2024). Evaluating generative artificial intelligence\textquotesingle s limitations in health policy identification and interpretation. \emph{PLOS ONE, 19}(12), e0312078. \url{https://doi.org/10.1371/journal.pone.0312078}

Zhu, Y., Yang, S., Zhu, J., \& Jiang, J. (2026). \emph{Agentic framework for political biography extraction} (arXiv:2603.18010). arXiv. \url{https://doi.org/10.48550/arXiv.2603.18010}

}

\section{Appendices}\label{appendices}

\subsection{Appendix A: Description of the data fields}\label{appendix-a-description-of-the-data-fields}

Table A1 describes all fields of the data model, and Table A2 the permitted values of fields with an enumerated list. The fields are listed under the names used in the output JSON. The descriptions are abridged from those in the schema that the agent receives as part of its brief; the full wording, including decision rules for borderline cases, is part of the schema. The record is hierarchical: an occupation × country pair contains one or more regulatory regimes, and each regime contains a list of qualification tracks and a list of reserved activities.

An empty value (null) means that the information was not found or does not apply to the regime. The model consistently distinguishes it from the values ``no'' and 0, which are positive findings: for example, practice\_years = 0 means that the track does not require practical experience, whereas an empty field means that the length of practical experience could not be established. All amounts are converted to euros at the current exchange rate. Free-text fields are generally in English, with local names of institutions and legislation in the original language.

{
\begin{longtable}[]{@{}
  >{\raggedright\arraybackslash}p{(\linewidth - 4\tabcolsep) * \real{0.2483}}
  >{\raggedright\arraybackslash}p{(\linewidth - 4\tabcolsep) * \real{0.1490}}
  >{\raggedright\arraybackslash}p{(\linewidth - 4\tabcolsep) * \real{0.6026}}@{}}
\caption*{Table A1: Data fields of the occupational regulation model}\\
\toprule\noalign{}
\begin{minipage}[b]{\linewidth}\raggedright
\textbf{Field}
\end{minipage} & \begin{minipage}[b]{\linewidth}\raggedright
\textbf{Type}
\end{minipage} & \begin{minipage}[b]{\linewidth}\raggedright
\textbf{Description}
\end{minipage} \\
\midrule\noalign{}
\endfirsthead
\toprule\noalign{}
\begin{minipage}[b]{\linewidth}\raggedright
\textbf{Field}
\end{minipage} & \begin{minipage}[b]{\linewidth}\raggedright
\textbf{Type}
\end{minipage} & \begin{minipage}[b]{\linewidth}\raggedright
\textbf{Description}
\end{minipage} \\
\midrule\noalign{}
\endhead
\bottomrule\noalign{}
\endlastfoot
\multicolumn{3}{@{}>{\raggedright\arraybackslash}p{(\linewidth - 4\tabcolsep) * \real{1.0000} + 4\tabcolsep}@{}}{%
\textbf{Occupation × country -- root of the record}} \\*
occupation\_\allowbreak{}name & text & Name of the occupation analyzed, i.e. a single market for professional services (e.g. dentists). \\
country & text & Country for which the regulation is described. \\
neighboring\_\allowbreak{}occupations & list of texts & Neighboring occupations specified in the input in order to delimit the profession; they are not themselves analyzed. The field is taken from the input and is not generated by the agent. \\
legal\_\allowbreak{}basis & list of texts & Main legislation governing entry into the occupation across all regimes, ordered by importance; includes the examination rules of chambers where these are a binding condition of entry. \\
notes & text & Information important for interpreting the data that has no field of its own: cross-cutting decisions on the structure of regimes, the context of reforms, etc. \\
regimes & list of regimes ($\geq$ 1) & Regulatory regimes, i.e. separately regulated areas of activity within the occupation (generally no more than five). An unregulated area is listed explicitly as a regime of type ``unregulated''. \\
\multicolumn{3}{@{}>{\raggedright\arraybackslash}p{(\linewidth - 4\tabcolsep) * \real{1.0000} + 4\tabcolsep}@{}}{%
\textbf{(a) Regime characteristics -- item of the regimes list}} \\*
slug & text & Stable identifier of the regime (lowercase letters without diacritics, underscores); used for references between runs and for matching with the reference dataset. \\
name & text & Short name of the area of activity: the local name of the profession or a brief description in English. \\
legal\_\allowbreak{}basis & text & Main legislation establishing the regulated status of the regime, cited as precisely as possible. \\
regulation\_\allowbreak{}type & enumerated (Table A2) & Form of regulation in a comparable typology; if more than one variant applies, the strictest is selected. Empty only if the status cannot be determined at all. \\
regulated\_\allowbreak{}entity & enumerated (Table A2) & To whom the authorization is tied: to each worker personally, or only to the business or its responsible representative. Completed only for licenses; left empty for certification, registration and unregulated regimes. \\
title\_\allowbreak{}protection & yes / no & Whether the use of the professional title is restricted by law, regardless of whether the activity is regulated (an unregulated regime may also have a protected title). \\
license\_\allowbreak{}process\_\allowbreak{}note & text & Discretionary licenses only: description of the discretionary step beyond the verification of formal requirements (e.g. a competition for a limited number of posts, an assessment of premises and financial standing). \\
notes & text & Information important for interpreting the regime that has no field of its own: what is explicitly outside the regime, fragmentation of the competent authorities, planned reforms. \\
\multicolumn{3}{@{}>{\raggedright\arraybackslash}p{(\linewidth - 4\tabcolsep) * \real{1.0000} + 4\tabcolsep}@{}}{%
\textbf{(a) Regime characteristics -- other entry requirements}} \\*
chamber\_\allowbreak{}membership\_\allowbreak{}required & yes / no & Whether membership in a professional chamber or association is required by law in order to perform the activity. \\
chamber\_\allowbreak{}name & text & Name of the chamber; empty if membership is not mandatory. \\
chamber\_\allowbreak{}annual\_\allowbreak{}fee\_\allowbreak{}eur & number (EUR) & Annual chamber membership fee at the actual current rate (not the statutory maximum); if it varies by region, a representative value. Excludes examination fees and the one-off enrollment fee. \\
authorization\_\allowbreak{}fee\_\allowbreak{}eur & number (EUR) & One-off fee on entry into the profession: the administrative fee for granting the authorization and the one-off chamber enrollment fee. Excludes annual fees and examination fees. \\
license\_\allowbreak{}renewal\_\allowbreak{}years & integer (years) & Interval after which the authorization must be renewed; empty if it is not renewed or the information was not found. \\
other\_\allowbreak{}requirements & list of enumerated values (Table A2) & Other mandatory entry requirements from a standardized list (clean criminal record, liability insurance, oath, etc.). \\
other\_\allowbreak{}requirements\_\allowbreak{}misc & list of texts & Mandatory entry requirements not covered by the list, stated briefly in free text (e.g. minimum age of 21, security clearance). \\
\multicolumn{3}{@{}>{\raggedright\arraybackslash}p{(\linewidth - 4\tabcolsep) * \real{1.0000} + 4\tabcolsep}@{}}{%
\textbf{(b) Qualification requirements -- field of the regime}} \\*
qualification\_\allowbreak{}tracks & list of tracks & All legally recognized domestic tracks to authorization (standard track, retraining, exemption based on practical experience, etc.); a candidate needs to complete only one of them. The recognition of foreign qualifications is not included. Empty for unregulated and registration regimes. \\
\multicolumn{3}{@{}>{\raggedright\arraybackslash}p{(\linewidth - 4\tabcolsep) * \real{1.0000} + 4\tabcolsep}@{}}{%
\textbf{(b) Qualification requirements -- item of the qualification\_\allowbreak{}tracks list}} \\*
track\_\allowbreak{}name & text & Short name of the track (e.g. ``vocational certificate'', ``Master's degree in law + notarial practice''). \\
education\_\allowbreak{}level & enumerated (Table A2) & Minimum required level of formal education; if the track accepts more than one level, the lowest is given. Empty if the track requires no education. \\
education\_\allowbreak{}field\_\allowbreak{}prescribed & yes / no & Whether a specific field of education is prescribed (no, if any field at the given level is sufficient or if education is not required). \\
education\_\allowbreak{}field & text & Required field (e.g. law, medicine, electrical engineering), if prescribed. \\
practice\_\allowbreak{}years & number (years) & Length of mandatory practical experience as a separate requirement, generally after completing education or, for tracks based solely on experience, in place of it. Also includes postgraduate training (legal traineeship, specialist training) if it is a condition of entry; excludes practical training that is an integral part of a study program. 0 = practical experience is not required. \\
professional\_\allowbreak{}exam\_\allowbreak{}required & yes / no & Whether the track is conditional on a standardized professional examination outside formal education. All of the following must apply: (1) it can be failed, (2) it has a defined content and an examining body (chamber, ministry, state commission), (3) it is mandatory for every candidate. Excludes final examinations of educational programs, language examinations, interviews and verification determined case by case for exemption tracks. \\
exam\_\allowbreak{}description & text & Brief description of the examination, or of the examinations in the order in which the candidate takes them, with the local name and the examining body. Always completed when an examination is required. \\
exam\_\allowbreak{}cost\_\allowbreak{}eur & number (EUR) & Fees for professional examinations on the given track, in total. Excludes enrollment and administrative fees. \\
course\_\allowbreak{}cost\_\allowbreak{}eur & number (EUR) & Price of the mandatory (retraining) course, excluding the examination fee. Often a market price that may not be traceable. \\
notes & text & Information important for interpreting the track that has no field of its own. \\
\multicolumn{3}{@{}>{\raggedright\arraybackslash}p{(\linewidth - 4\tabcolsep) * \real{1.0000} + 4\tabcolsep}@{}}{%
\textbf{(c) Reserved activities -- field of the regime}} \\*
reserved\_\allowbreak{}activities & list of activities & Activities that only the holder of the authorization may perform and that are prohibited to others; not the entire content of the profession. An activity remains reserved even if another regime may also perform it. Empty for unregulated and registration regimes, which is in itself a finding. \\
\multicolumn{3}{@{}>{\raggedright\arraybackslash}p{(\linewidth - 4\tabcolsep) * \real{1.0000} + 4\tabcolsep}@{}}{%
\textbf{(c) Reserved activities -- item of the reserved\_\allowbreak{}activities list}} \\*
activity & text & One specific reserved activity at the level of granularity used in the legislation (no finer); not the name of a profession or title. \\
legal\_\allowbreak{}basis & text & Provision that reserves the activity, cited as precisely as possible. This is often a different piece of legislation from the licensing act, namely the act regulating the activity itself. \\
constraint & text & Condition under which the reservation applies: only for independent practice, only for commercial purposes, ``on a continuous basis for remuneration'', etc. Empty = the reservation applies unconditionally. \\
threshold & text & Quantitative or categorical threshold of the reservation, including the unit and source (e.g. only above 1,000 V). Empty = no threshold. \\
regulated\_\allowbreak{}specialization & text & Specialization to which the reservation is tied if the law reserves the activity only for its holders; must correspond to an item in the regulated\_\allowbreak{}specializations list. Empty = the reservation applies to all holders of the authorization. \\
\multicolumn{3}{@{}>{\raggedright\arraybackslash}p{(\linewidth - 4\tabcolsep) * \real{1.0000} + 4\tabcolsep}@{}}{%
\textbf{(d) Specializations -- field of the regime}} \\*
regulated\_\allowbreak{}specializations & list of texts & Names of field-specific variants of the same authorization that are obtained through the same entry track (same education, practical experience and process, with at most a field-specific difference in examination content). A variant with an additional qualification requirement is a separate regime; voluntary add-ons without reserved activities are not recorded. \\
\end{longtable}
}

{
\begin{longtable}[]{@{}
  >{\raggedright\arraybackslash}p{(\linewidth - 4\tabcolsep) * \real{0.2815}}
  >{\raggedright\arraybackslash}p{(\linewidth - 4\tabcolsep) * \real{0.2263}}
  >{\raggedright\arraybackslash}p{(\linewidth - 4\tabcolsep) * \real{0.4923}}@{}}
\caption*{Table A2: Enumerated lists of the data model}\\
\toprule\noalign{}
\begin{minipage}[b]{\linewidth}\raggedright
\textbf{Value}
\end{minipage} & \begin{minipage}[b]{\linewidth}\raggedright
\textbf{Meaning}
\end{minipage} & \begin{minipage}[b]{\linewidth}\raggedright
\textbf{Definition}
\end{minipage} \\
\midrule\noalign{}
\endfirsthead
\toprule\noalign{}
\begin{minipage}[b]{\linewidth}\raggedright
\textbf{Value}
\end{minipage} & \begin{minipage}[b]{\linewidth}\raggedright
\textbf{Meaning}
\end{minipage} & \begin{minipage}[b]{\linewidth}\raggedright
\textbf{Definition}
\end{minipage} \\
\midrule\noalign{}
\endhead
\bottomrule\noalign{}
\endlastfoot
\multicolumn{3}{@{}>{\raggedright\arraybackslash}p{(\linewidth - 4\tabcolsep) * \real{1.0000} + 4\tabcolsep}@{}}{%
\textbf{regulation\_\allowbreak{}type -- type of regulation (from the strictest)}} \\*
licensed\_\allowbreak{}discretionary & discretionary license & A qualification requirement combined with discretion on the part of the authority beyond the verification of formal requirements: an assessment of premises or financial standing (Czech concession-based trades (koncesovaná živnost), weapons, pyrotechnics) or a competition for a limited number of posts (notaries, enforcement agents). \\
licensed\_\allowbreak{}automatic & automatic license & A qualification requirement; meeting the formal requirements gives rise to an entitlement to the authorization (Czech craft and regulated trades (řemeslná and vázaná živnost), registration after passing the bar examination, the German Approbation). \\
certification & certification & A voluntary system; anyone may perform the activity, while certified persons hold a recognized designation. \\
registration & registration & Mandatory occupation-specific registration without a qualification requirement. General business registration available to anyone (the Czech unqualified trade (volná živnost), the commercial register) does not belong here; such a regime is unregulated. \\
unregulated & unregulated & No occupation-specific requirement; recorded as a positive finding. \\
\multicolumn{3}{@{}>{\raggedright\arraybackslash}p{(\linewidth - 4\tabcolsep) * \real{1.0000} + 4\tabcolsep}@{}}{%
\textbf{regulated\_\allowbreak{}entity -- to whom the authorization is tied}} \\*
individual & individual & Everyone who performs the activity must hold the authorization personally; it cannot be transferred (physician, notary, advocate). \\
business & business / responsible representative & The authorization is held only by the operator or its responsible representative, and employees work under it (typically trade licensing regimes). \\
\multicolumn{3}{@{}>{\raggedright\arraybackslash}p{(\linewidth - 4\tabcolsep) * \real{1.0000} + 4\tabcolsep}@{}}{%
\textbf{education\_\allowbreak{}level -- minimum level of education (categories linked to ISCED)}} \\*
primary & primary (first stage) & \\
lower\_\allowbreak{}secondary & lower secondary & Completed compulsory education. \\
upper\_\allowbreak{}secondary\_\allowbreak{}general & upper secondary, general & E.g. a general upper secondary school-leaving examination (maturita). \\
upper\_\allowbreak{}secondary\_\allowbreak{}vocational & upper secondary, vocational & E.g. a vocational certificate or a vocational school-leaving examination. \\
post\_\allowbreak{}secondary\_\allowbreak{}non\_\allowbreak{}tertiary & post-secondary non-tertiary & In the data model, this also includes the Czech tertiary professional school (VOŠ) and the German Meister. \\
short\_\allowbreak{}cycle\_\allowbreak{}tertiary & short-cycle tertiary & Approximately two years of tertiary education (ISCED 5), e.g. the Dutch MBO-4, the British HND. \\
bachelor & bachelor's & Bc., the Dutch HBO. \\
master & master's & Mgr., Ing., MSc. and equivalents. \\
doctorate & doctoral & \\
\multicolumn{3}{@{}>{\raggedright\arraybackslash}p{(\linewidth - 4\tabcolsep) * \real{1.0000} + 4\tabcolsep}@{}}{%
\textbf{other\_\allowbreak{}requirements -- other entry requirements}} \\*
criminal\_\allowbreak{}record\_\allowbreak{}check & clean criminal record & Extract from the criminal register. \\
health\_\allowbreak{}certificate & medical fitness & \\
no\_\allowbreak{}bankruptcy & no insolvency & The applicant is not insolvent or bankrupt. \\
no\_\allowbreak{}disciplinary\_\allowbreak{}action & no disciplinary action & \\
financial\_\allowbreak{}capacity & financial capacity & \\
liability\_\allowbreak{}insurance & liability insurance & \\
language\_\allowbreak{}exam & language examination & \\
oath & oath & \\
continuing\_\allowbreak{}education & continuing education & Mandatory continuing education of the authorization holder. \\
citizenship & citizenship & \\
\end{longtable}
}

\end{document}